\documentclass[11pt,a4paper]{article}
\usepackage{jheppub}
\usepackage{natbib}
\usepackage{graphicx}
\usepackage{cases}
\usepackage[dvipsnames]{xcolor}
\usepackage{mathtools}
\usepackage{hyperref}
\usepackage{float}
\usepackage{comment}
\usepackage{multirow}
\usepackage[overload]{empheq}
\usepackage[normalem]{ulem}
\usepackage{orcidlink}
\usepackage{rorlink}
\usepackage{bm}
\usepackage{enumitem}
\usepackage{cancel}
\usepackage[T1]{fontenc}

\definecolor{Blu}{rgb}{0.,0.,1.}

\author[a]{Marco Cirelli$^{\ \orcidlink{0000-0002-4264-6323}}$}
\author[a,b]{\ \ Arpan Kar$^{\, \orcidlink{0000-0002-2993-3336}}$}
\affiliation[a]{Laboratoire de Physique Théorique et Hautes Énergies (\href{https://www.lpthe.jussieu.fr}{LPTHE})$^{\ \rorlink{https://ror.org/02mph9k76}}$,\\ CNRS $\&$ Sorbonne Université,
4 Place Jussieu, Paris, France}
\affiliation[b]{\href{https://physth.ulb.be/}{Service de Physique Théorique}, Université Libre de Bruxelles$^{\ \rorlink{https://ror.org/01r9htc13}}$, \\
Boulevard du Triomphe (Campus de la Plaine), Bruxelles, Belgium}

\emailAdd{marco.cirelli@gmail.com}
\emailAdd{arpankarphys@gmail.com}

\title{Super-heavy annihilating dark matter\\ at present and upcoming neutrino telescopes}

\abstract{We consider the signals in neutrino telescopes of the annihilations of super-heavy Dark Matter (DM), i.e.~particles with a mass beyond the unitarity bound of $\sim$ 100 TeV and up to a few EeV. 
We include the galactic as well as extra-galactic component, we consider different possible annihilation channels and we assess the impact of astrophysical uncertainties.
We find that the current data from {\sc Icecube} allow to constrain the DM annihilation cross-section in significant portions of the parameter space that were allowed by previous bounds, between $\sim$1 PeV and 1 EeV. The results from upcoming telescopes such as {\sc Icecube-Gen2}, {\sc Grand}, {\sc P-One} and {\sc Trident} will allow to explore the parameter space further, both at smaller and larger DM masses. We also interpret the results as constraints on the size of composite DM.}

\begin{document}

\maketitle

\section{Introduction}
\label{sec:introduction}

The searches for particle Dark Matter (DM) have explored, in the last decades, large portions of the huge viable mass range, which extends from $10^{-21}$ eV to the Planck mass, and even beyond in case of composite macroscopic objects~\cite{Cirelli:2024ssz}. 
Indirect searches, in particular, aim at detecting the products of the annihilations or decays of DM particles in the galactic halo and in the intergalactic environment, making use of various messengers such as charged anti-particles (positrons, antiprotons, antinuclei), gamma rays and neutrinos. 

One region of mass that has been explored in great detail is the one around the weak scale (from a few GeV to about 100 TeV), essentially because, for these masses and for typically weak annihilation cross-section, the DM cosmological abundance can be naturally produced. 
The upper edge of this region is dictated by the unitarity argument. Under such an argument, 
the velocity averaged annihilation cross-section 
$\langle \sigma v \rangle$ of a DM particle (in the $s$-wave annihilation case) 
is bounded by: $\langle \sigma v \rangle \lesssim \frac{4\pi}{m^2_{\rm DM} v_{\rm rel}}$, 
where $m_{\rm DM}$ is the DM mass and $v_{\rm rel}$ is the relative velocity of annihilating DM particles. 
Assuming standard thermal freeze-out DM, this sets a theoretical 
upper limit on the mass of annihilating DM $m_{\rm DM} \lesssim 200$ TeV 
(for typical values of $v_{\rm rel}$ in today's galaxies) 
\cite{PhysRevLett.64.615, Smirnov:2019ngs}.
Because of this reason, the focus of indirect searches of DM heavier than that value has been on decaying, rather than annihilating, DM (see for instance~\cite{Esmaili:2012us,Esmaili:2013gha,Feldstein:2013kka,Ema:2013nda,Esmaili:2014rma,Rott:2014kfa,Bhattacharya:2014vwa,Murase:2015gea,Ema:2014ufa,Kalashev:2016cre,Cohen:2016uyg,IceCube:2018tkk,Sui:2018bbh,Kachelriess:2018rty,Viana:2019ucn,Chianese:2019kyl,Ishiwata:2019aet,Neronov:2020wir,Esmaili:2021yaw,Maity:2021umk,IceCube:2021sog,LHAASO:2022yxw,Song:2023xdk,HAWC:2023bti,Das:2023wtk,Borah:2025igh,Dubey:2025ouh,Rocamora:2025ddt,Chianese:2026cfz,KM3NeT:2026flu}).

\medskip

However, the unitarity bound can be overcome, as soon as one admits deviations from the standard scenario of particle Dark Matter which is thermally produced, typically by 2-to-2 annihilation processes.
For instance, some models of non-standard cosmological histories foresee a period of dilution that allows DM to be super-heavy without being too abundant \cite{Hooper:2013nia,Berlin:2016vnh,Berlin:2016gtr,Cirelli:2018iax,Bramante:2017obj}, or a late-time reheating phase that achieves the same result \cite{Harigaya:2014waa}.
Models in which the DM thermal production depends on the interactions with another abundant state, rather than by standard 2-to-2 annihilations, can result in super-heavy candidates \cite{Kim:2019udq,Kramer:2020sbb,Frumkin:2022ror,Bringmann:2021tjr,Bhatia:2026kvp}.
Models featuring non-thermal DM production, e.g.~via bubble collisions, bubble compression, phase transitions or supercooling \cite{Falkowski:2012fb,Baldes:2023cih,Baldes:2022oev,Baker:2019ndr,Chway:2019kft,Azatov:2021ifm,Hambye:2018qjv,Baldes:2021aph,An:2022toi,Huang:2026qdc,An:2026sdu}, can generically produce super-heavy DM.
Also, if DM is not an elementary particle but rather a composite one, its large geometrical annihilation cross-section can allow for very large masses compatibly with the cosmological abundance \cite{Harigaya:2016nlg,Contino:2018crt,Tak:2022vkb}. 
See \cite{Bi:2022yyg,Carney:2022gse} for recent, more extensive reviews.

\medskip

It is thus worth investigating the case of annihilating DM with a mass heavier than the unitarity bound, which is a largely unexplored scenario (for previous work, see \cite{Murase:2012xs,Murase:2012rd,HAWC:2017udy,Arguelles:2019boy,Song:2024vdc,Dubey:2026jfa}). 

For definiteness, we will refer to DM with a mass above $\sim$100 TeV and up to 1 EeV as {\em super-heavy DM} (SHDM), while DM with a mass above 1 EeV will be denoted as {\em ultra-heavy} (UHDM), in loose analogy with the conventional definition of ultra-high energy cosmic rays (UHECR) above an energy of 1 EeV. Our focus in this work will mostly be on SHDM.

\medskip

At these very large masses, hence very large energies of the annihilation products, neutrinos are particularly valuable messengers. Being charge-less and only weakly interacting, they travel undeflected by magnetic fields and unattenuated by interactions with background photons. 
On the other hand, huge detectors are needed. Fortunately, in addition to the existing {\sc Icecube} detector, several other  neutrino telescopes are being constructed or planned (see section \ref{sec:present_upcoming_NTs}). We will therefore focus on the signals from SHDM annihilations that can be collected by these experiments, and assess their current status and future potential. 

\medskip

The rest of this paper is organized as follows. In Sec.~\ref{sec:DM_flux} we review the production of high-energy neutrino fluxes from DM annihilations, in the galaxy and in the extra-galactic environment. 
In Sec.~\ref{sec:present_upcoming_NTs} we present the specifics of the present and future neutrino telescopes that we consider, and specify our method of statistical analysis. 
In Sec.~\ref{sec:results} we present our results, and in Sec.~\ref{sec:Conclusions} we conclude.

\section{Diffuse neutrino flux from super-heavy DM annihilation}
\label{sec:DM_flux}

In this work we focus on the high-energy neutrino signals 
originating from the annihilation of DM particles with masses in the range 
$10^5 \, {\rm GeV} \lesssim m_{\rm DM} \lesssim 10^{10} \, {\rm GeV}$, i.e.~$100 \, {\rm TeV} \lesssim m_{\rm DM} \lesssim 10 \, {\rm EeV}$, roughly coinciding with the SHDM regime as defined above. 

\medskip

We consider the following 2-body and 4-body annihilation channels (one channel at a time): 
\begin{eqnarray*}
{\rm DM} \, {\rm DM} \, &\rightarrow& \, \tau^+\tau^-, \, \mu^+\mu^-, \, e^+e^-, \, \nu\bar{\nu}, \, 
b\bar{b}, \, t\bar{t}, \, W^+W^-, \, \gamma \gamma, \, hh, \, q\bar{q} \nonumber\\
{\rm DM} \, {\rm DM} \, &\rightarrow& \, VV \rightarrow 4\tau, \, 4\mu, 
\, 4e.
\end{eqnarray*} 
Note that, for $\nu\bar{\nu}$ and $q\bar{q}$ channels, 
we assume respectively an equal weight of 1/3 for the three 
flavors of neutrinos ($\nu_e$, $\nu_\mu$ and $\nu_\tau$) and light quarks ($u$, $d$ and $s$). 
The particle $V$ corresponds to a `light' mediator (with a mass $m_V = 1$ TeV for definiteness, hence much lighter than the DM mass) that couples to the SM fermions. The above scenarios include more or less all possible annihilation channels for 
SHDM particles annihilating into SM particles.

\medskip

The total neutrino signal is composed of two contributions: the one produced by SHDM annihilation in the galactic halo and the one produced by annihilations in the intergalactic medium through-out cosmic time. 

Concerning the former one, the differential flux of neutrinos and anti-neutrinos of all flavors (summed), per unit energy and solid angle produced by the annihilation of (self-conjugate) SHDM particles in the Galaxy is given by: 
\begin{equation}
\frac{d\phi^{\rm Gal}_{3\nu+3\bar\nu}}{dE_\nu \, d\Omega} = 
\frac{1}{4\pi} \frac{\langle \sigma v \rangle}{2 m^2_{\rm DM}} 
\frac{dN_{3\nu+3\bar\nu}}{dE_\nu} \, 
J_{\rm exp} (\ell,b) \, .
\label{eq:DM_flux_Galactic}
\end{equation}
with $\langle \sigma v \rangle$ the velocity-averaged annihilation cross-section. 
The all-flavor neutrino plus anti-neutrino spectra $\frac{dN_{3\nu+3\bar\nu}}{dE_\nu}$ for different annihilation channels are obtained from 
\texttt{HDMSpectra}~\cite{Bauer:2020jay}\footnote{For the few 
4-body leptonic annihilation channels considered here, 
we calculate the corresponding neutrino spectra 
in the following way. 
First we obtain the neutrino spectra (from \texttt{HDMSpectra}) 
produced in the final state of the decay of the mediator $V$ (of mass $m_V$) at rest, 
$V \rightarrow l^+l^-$. Then we boost such spectra into the DM center of mass frame 
(where each $V$ particle produced in the annihilation 
${\rm DM}\, {\rm DM} \, \rightarrow \, VV$ carries an energy $m_{\rm DM}$) using 
the analytical expression provided, e.g., in \cite{Donato:2003xg,Cirelli:2020bpc}.}, which includes electroweak radiation whose significance become important at high DM masses such as those considered here.
The factor $J_{\rm exp}(\ell,b)$ is expressed as: 
\begin{equation}
J_{\rm exp}(\ell,b) = \int_{\rm l.o.s} ds \, \, \rho^2_{\rm DM} (r(s, \ell, b)) 
\, \, \mathcal{F}_{\rm exp}(\ell,b) \, ,
\label{eq:J_factor} 
\end{equation} 
where, as usual, $\rho_{\rm DM}(r)$ describes the radial profile of the 
galactic DM density with $s$ and $(\ell, b)$ 
are the line-of-sight and the galactic coordinates, respectively. 
We consider the standard NFW DM profile \cite{Navarro:1996gj} 
used in \cite{Das:2024bed, Berghaus:2025jwb} (similar to the one used in \cite{Cirelli:2025qxx}) as our reference DM profile. In addition, we will also discuss in 
Sec.~\ref{sec:NT_bounds_projs} the effects of making other choices. 

In eq.~\eqref{eq:J_factor} the function $\mathcal{F}_{\rm exp}(\ell,b)$ is specific to each experiment and corresponds to the {\it fractional visibility} of a neutrino experiment 
towards a galactic neutrino source located at a coordinate $(\ell,b)$ (see \cite{Aloisio:2025nts, Chianese:2026cfz} in the context of decaying DM). 
In practice, the visibility of an experiment is defined as the fraction of the day 
that the source lies within a certain interval of the zenith angle\footnote{We remind that $\theta_z$ is defined, for any given point at the surface of the Earth, as the angle between a direction in the sky and the straight vertical line passing through that point. Hence $\theta_z = 0^\circ$ corresponds to an object being directly overhead, $\theta_z = 90^\circ$ to one being on the horizon and $\theta_z = 180^\circ$ towards the ground (at the nadir).} $\theta_z$. This limits the effective field-of-view of the experiment in a way that depends on the location of the detector and on the range of $\theta_z$ accessible to the experiment. 
For example, considering the {\sc Icecube} searches for extremely-high-energy neutrinos, 
the corresponding zenith angle is limited to 
$0^\circ \lesssim \theta_z \lesssim 100^\circ$~\cite{IceCubeCollaborationSS:2025jbi, Albuquerque:2000rk} due to the fact that neutrinos with very high energies ($E_\nu \gtrsim 100$ TeV) can be observed only through down-going and horizontal events because of the 
absorption by the Earth \cite{IceCubeCollaborationSS:2025jbi}. 
For the upcoming experiment {\sc Grand}, this range of $\theta_z$ is considered to be 
$85^\circ \lesssim \theta_z \lesssim 95^\circ$ \cite{GRAND:2018iaj} (see below), corresponding to the fact that only Earth-skimming neutrinos produce the needed air-shower. 

For each of the neutrino telescopes considered in this work (see Sec.~\ref{sec:present_upcoming_NTs}),
the fractional visibility function $\mathcal{F}_{\rm exp} (\delta)$ is calculated as a function of the declination\footnote{We remind that $\delta$, for any object in the sky, is defined as the angle between the object's position and the celestial equator. Hence the north celestial pole has $\delta = +90^\circ$, an object lying on the celestial equator has $\delta = 0^\circ$ and the south celestial pole has $\delta = -90^\circ$. The celestial equator is the projection on the celestial sphere of the equator of the Earth. Thus $\delta$ can be interpreted as the analog on the celestial sphere of the terrestrial latitude. It does not translates directly into the galactic latitude $b$, because the plane of the ecliptic is tilted with respect to the galactic plane, and the axis of the Earth is tilted with respect to the plane of the ecliptic.} $\delta$, using the publicly available code \cite{km3net_2024_10955399} and then transformed into the function $\mathcal{F}_{\rm exp}(\ell,b)$ by a change of coordinates.
The resulting functions are similar to those depicted in Fig.~1 of \cite{Aloisio:2025nts}. 

As a last step, we integrate eq.~\ref{eq:DM_flux_ExGalactic} and average over the whole sky, in order to compare with the sky-averaged galactic neutrino flux provided by most of the considered experiments.

\medskip

Concerning the extra-galactic contribution: the differential flux of neutrinos and anti-neutrinos produced by the annihilation of SHDM particles outside of the Galaxy is computed as \cite{Bhattacharya:2019ucd, Das:2024bed}: 
\begin{equation}
\frac{d\phi^{\rm Ex-Gal}_{3\nu+3\bar\nu}}{dE_\nu \, d\Omega} = 
\frac{\mathcal{F}_{\rm exp}(\ell,b)}{4\pi} \frac{\langle \sigma v \rangle}{2 m^2_{\rm DM}} 
\Omega^2_{\rm DM} \rho^2_{\rm crit} \int^{\infty}_0 \frac{dz}{H(z)} \, (1+z)^3 \, \zeta(z) \, 
\left.\frac{dN_{3\nu+3\bar\nu}}{dE'_\nu}\right\vert_{E'_\nu = E_\nu (1+z)} \, ,
\label{eq:DM_flux_ExGalactic}
\end{equation}
where the fractional visibility $\mathcal{F}_{\rm exp}(\ell,b)$ is now an overall factor since the flux is isotropic. 
Here $H(z) = H_0 \sqrt{\Omega_m (1+z)^3 +\Omega_\Lambda}$ is the expansion rate of 
the Universe at a redshift $z$, in terms of the cosmological parameters $H_0$, $\rho_{\rm crit}$, $\Omega_m$ and $\Omega_\Lambda$, for which we adopt the values in \cite{Planck:2018vyg}.
The integration over $z$ formally runs from 0 to $\infty$, but in practice the integrand is sensitive only up to a maximum value of $z \simeq 100$. 
Finally, the dimensionless quantity $\zeta(z)$ takes into account the effect of the non-homogeneous 
DM clustering. For this, we consider the following prescription \cite{Bhattacharya:2019ucd,Sefusatti:2014vha}: 
\begin{equation}
(1+z)^3 \, \zeta(z) \, H_0 / H(z) \simeq 10^5 \times \xi ,
\label{eq:ExGalacticBoost}
\end{equation} 
Here $\xi$ is normalization value, which we fix at $\xi = 1$ by default. 
We will however discuss in Sec.~\ref{sec:NT_bounds_projs} the effects of varying it 
in the range $[10^{-2} - 10^2]$, 
which covers the range of uncertainty of the DM clumping discussed 
in \cite{Sefusatti:2014vha, Moline:2014xua, Bhattacharya:2019ucd}. 

\bigskip

The total diffuse neutrino plus anti-neutrino flux for all the flavors, 
induced by the DM annihilation into a given annihilation channel 
is hence given by 
\begin{equation}
\frac{d\phi^{\rm DM}_{3\nu+3\bar\nu}}{dE_\nu \, d\Omega} = 
\frac{d\phi^{\rm Gal}_{3\nu+3\bar\nu}}{dE_\nu \, d\Omega} + 
\frac{d\phi^{\rm Ex-Gal}_{3\nu+3\bar\nu}}{dE_\nu \, d\Omega} \, ,
\label{eq:tot_DM_flux}
\end{equation} 
with the corresponding differential flux per flavor given by
\begin{equation}
\frac{d\phi^{\rm DM}_{\nu+\bar\nu}}{dE_\nu \, d\Omega} = \frac{1}{3} \, 
\frac{d\phi^{\rm DM}_{3\nu+3\bar\nu}}{dE_\nu \, d\Omega} \, ,
\label{eq:DM_flux_flavor}
\end{equation}
where an equal flavor composition at the Earth is assumed. 

\medskip

\begin{figure*}[ht!]
\centering
\includegraphics[width=0.8\textwidth]{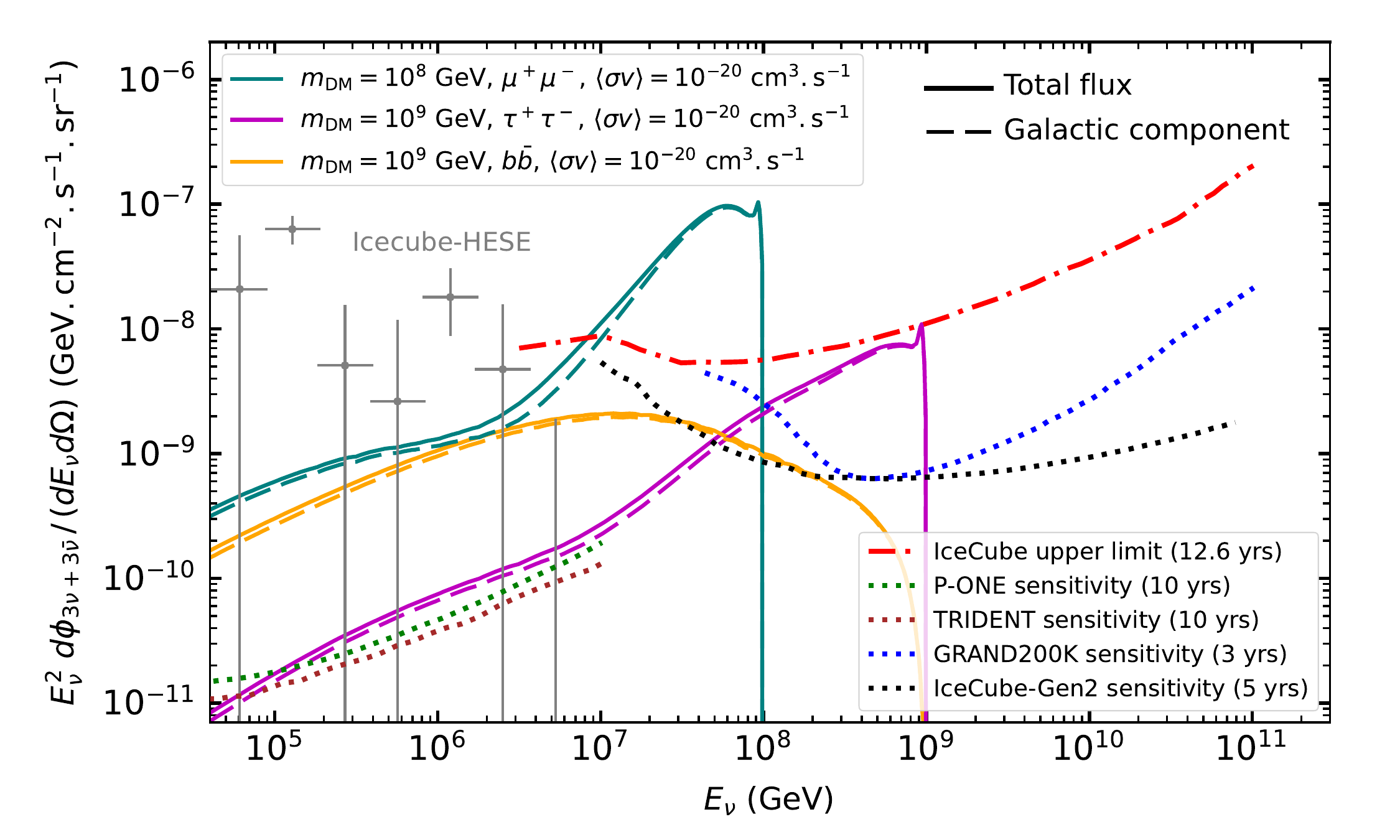}
\vspace{-1mm}
\caption{\em Illustration of the {\bfseries all-flavor differential neutrino flux} induced by the annihilations of SHDM particles of masses $10^8$ GeV (into the $\mu^+\mu^-$ channel) and $10^9$ GeV (into the $\tau^+\tau^-$ and $b\bar{b}$ channels), {\bfseries compared with experimental bounds and sensitivities}. 
The solid lines represent the total flux, while the dashed lines correspond to the galactic contribution only, which is however always dominant in the chosen conditions.
The red dashed-dotted line represents the differential upper limit (90\% C.L.) 
on the extremely-high-energy (EHE) diffuse neutrino flux obtained 
in 12.6 years of {\sc Icecube} observation \cite{IceCubeCollaborationSS:2025jbi, DVN/JHK49D_2025}. 
The green, brown, blue and black dotted curves indicate the 
90\% C.L.~flux sensitivities (for different observation times) for 
{\sc P-One, Trident, Grand} and {\sc Icecube-Gen2}, respectively (see Sec.~\ref{sec:NT_projections}). 
The EHE diffuse neutrino flux observed previously by {\sc Icecube}-HESE~\cite{IceCube:2020wum} 
is shown with gray data points, for comparison.
}
\label{fig:DM_fluxes}
\end{figure*}

A few examples of the diffuse neutrino flux per unit solid angle 
(averaged over the full-sky $\Delta \Omega = 4\pi$) are shown in Fig.~\ref{fig:DM_fluxes}. 
In this particular figure no energy resolution is considered and 
the fractional visibility $\mathcal{F}_{\rm exp}$ for the galactic flux 
is assumed to be 1. 
The DM signals are compared with the differential upper limit 
on the extremely-high-energy (EHE) diffuse neutrino flux obtained 
in 12.6 years of {\sc Icecube} observations~\cite{IceCubeCollaborationSS:2025jbi, DVN/JHK49D_2025} 
and to the flux sensitivities of the upcoming high energy neutrino telescopes 
{\sc P-One}, {\sc Trident}, {\sc Grand} and {\sc Icecube-Gen2} (see Sec.~\ref{sec:present_upcoming_NTs} for details).

\bigskip

Before concluding this section, let us note that we neglect the absorption or attenuation of the neutrinos due to their interactions with the cosmic neutrino background (C$\nu$B) during their propagation in the 
extra-galactic medium. This is justified because, as shown in \cite{Das:2024bed}, such an effect is expected to be important for cosmological neutrinos with energies above $10^{12} - 10^{13}$ GeV, a range which is well beyond the DM mass scale considered here. 

Also, there could be in principle an additional attenuation of high-energy neutrinos due to 
their scatterings with the DM particles themselves in the 
extra-galactic domain as well as in the galactic halo. The strength of such an 
attenuation is determined by the quantity $\sigma_{\rm DM \nu} / m_{\rm DM}$, where 
$\sigma_{\rm DM \nu}$ is the cross-section for the potential DM-$\nu$ scattering; 
see \cite{Choi:2019ixb, Esteban:2025wbv}.  
A sizable attenuation requires the somewhat large values of $\sigma_{\rm DM \nu} / m_{\rm DM} \gtrsim 5.1 \times 10^{-23}$ cm$^2$/GeV (if using the 290 TeV {\sc Icecube} event) or $\sigma_{\rm DM \nu} / m_{\rm DM} \gtrsim 4 \times 10^{-22}$ cm$^2$/GeV (if using the $\sim$220 PeV {\sc Km3Net} event) \cite{Choi:2019ixb, Esteban:2025wbv}.
Hence, such an effect can be important for a very large cross-section or for light DM masses, much lighter than the ones considered here (see, e.g., \cite{Arguelles:2017atb, Choi:2019ixb, IceCube:2022clp, Ferrer:2022kei, Dev:2025tdv}). 
On the other hand, the implementation within the same framework of DM annihilations (relevant for the neutrino signals studied in this work) and of DM scattering with neutrinos (relevant for attenuation) would require specifying a model with definite assumptions (see e.g.~\cite{Pandey:2018wvh, IceCube:2022clp}). 
For example, considering a dark $U(1)$ model (as studied in \cite{Cirelli:2018iax}) 
SHDM particles can pair-annihilate into charged leptons (and thus produce strong $\nu$-signals), but they do not have any scattering with neutrinos at tree-level. 
Finally, a large $\sigma_{\rm DM \nu}$, required for a significant neutrino attenuation for SHDM, may lead to a large cross-section of SHDM with nucleons which is excluded~\cite{Albuquerque:2000rk}.

\section{Present and upcoming high-energy neutrino telescope observations} 
\label{sec:present_upcoming_NTs}

As mentioned previously, we focus here on the high-energy neutrino signals 
originating from the annihilation of SHDM particles with a mass 
in the range $10^5 \, {\rm GeV} \lesssim m_{\rm DM} \lesssim 10^{10} \, {\rm GeV}$.
Such mass scales correspond to the neutrino energies that fall inside the 
sensitivity range of the telescopes considered here. 
Also, such a mass range lies between the two mass domains studied in 
\cite{Bhattacharya:2019ucd, Desai:2023zsb, Wang:2026kka, Chanda:2026ffi, Mukhopadhyay:2026eod} and \cite{Das:2024bed}, respectively, 
corresponding to high energy neutrino telescope observations.

\subsection{{\sc Icecube} upper limit on the diffuse high-energy neutrino flux} 
\label{sec:IceCube_limit}

We consider the upper limit on the extremely-high-energy (EHE) diffuse neutrino flux reported in the latest {\sc Icecube} results~\cite{IceCubeCollaborationSS:2025jbi, DVN/JHK49D_2025}.  
This upper limit is obtained using 12.6 yrs of {\sc Icecube} data and 
is provided at 90\% C.L. on the diffuse differential neutrino flux 
(for $\nu + \bar{\nu}$) for all-flavors. It constrains the all-flavor neutrino flux at $10^9$ GeV at a level of 
$E^2_\nu \ \ d\phi^{\nu+\bar{\nu}}_{\rm all-flavor}/{dE_{\nu}d\Omega} \lesssim 10^{-8}$ $\rm GeV\,cm^{-2}\,s^{-1}\,sr^{-1}$. 
This is the most stringent limit to date and is shown 
in Fig.~\ref{fig:DM_fluxes} as a red dashed-dotted line.\footnote{This same {\sc Icecube} upper limit has been studied 
also in \cite{Kohri:2025bsn, Murase:2025uwv, Aloisio:2025nts}, 
in the context of decaying SHDM.} 

We make use of this {\sc Icecube}-EHE result by taking the following two approaches.

\subsubsection{Simplified approach: Approach I} 
\label{sec:Approach_1}

In this simplified approach we require that the SHDM-annihilation-induced total neutrino flux alone does not overshoots the above-mentioned EHE differential 
flux limit from {\sc Icecube} in any energy bin. This produces a conservative upper bound, in the sense that the limit is considered to be saturated by the predicted flux from SHDM only, 
without taking any assumption on the additional contribution from any astrophysical background.

The total DM signal is given as 
\begin{equation}
\frac{d\Phi^{\rm DM}_{3\nu+3\bar{\nu}}}{dE_\nu} = \frac{1}{\Delta \Omega_{\rm exp}} \int_{\Delta \Omega_{\rm exp}} 
d\Omega \,\, \left\lbrace \frac{d\phi^{\rm Gal}_{3\nu+3\bar{\nu}}}{dE_\nu d\Omega} + 
\frac{d\phi^{\rm Ex-Gal}_{3\nu+3\bar{\nu}}}{dE_\nu d\Omega} \right\rbrace \, ,
\end{equation}
with $\frac{d\phi^{\rm Gal}_{3\nu+3\bar{\nu}}}{dE_\nu d\Omega}$ and 
$\frac{d\phi^{\rm Ex-Gal}_{3\nu+3\bar{\nu}}}{dE_\nu d\Omega}$ given by 
Eq.~\eqref{eq:DM_flux_Galactic} and \eqref{eq:DM_flux_ExGalactic}, respectively. 
$\Delta \Omega_{\rm exp}$ is the total 
field-of-view in the sky covered by 
the observing telescope: for {\sc Icecube}, $\Delta \Omega_{\rm exp} \simeq 0.6\times(4\pi)$ 
corresponding to $0^\circ \lesssim \theta_Z \lesssim 100^\circ$~\cite{Aloisio:2025nts}. 

In order to take into account a finite energy resolution, the DM signal is convoluted with a gaussian function characterized by $\delta E / E = 10^{\sigma}$ with 
$\sigma = 0.1$, in agreement with the way in which the data are provided in~\cite{DVN/JHK49D_2025}. This is typical for high-energy 
neutrino telescopes~\cite{Aguilar:2021uzt, Fiorillo:2023clw}.

In order to include a finite energy resolution, the DM signal is convoluted with a gaussian function characterized by $\delta E / E = 10^{\sigma}$ with 
$\sigma = 0.1$, in agreement with the way in which the data are provided in~\cite{DVN/JHK49D_2025}. This is typical for high-energy 
neutrino telescopes~\cite{Aguilar:2021uzt, Fiorillo:2023clw}.

The corresponding upper bounds obtained in this approach 
are presented in Sec.~\ref{sec:results} 
in the $m_{\rm DM} - \langle \sigma v \rangle$ plane with thick red solid curves.

\subsubsection{Statistical approach: Approach II} 
\label{sec:Approach_2}

In this second case, we obtain an upper bound on SHDM following 
a statistical approach similar to the one used in \cite{Aloisio:2025nts} 
(in the context of a decaying DM~\footnote{We verified that, 
using this approach, we obtain a limit on the 
lifetime of a heavy decaying DM 
(${\rm DM} \rightarrow b\bar{b}$ or ${\rm DM} \rightarrow \nu\bar{\nu}$) 
that is consistent with the results presented in \cite{Aloisio:2025nts}.}). 
We define the likelihood function 
\begin{equation}
\mathcal{L}(m_{\rm DM}, \langle \sigma v \rangle) = \mathcal{P}(N_{\rm obs}|N_{{\rm model}}) 
\,\,\, {\rm exp} \left[ -\frac{\chi^2_\nu}{2} \right] \, 
{\rm exp} \left[ -\frac{f^2_{\rm G\nu}}{2 \sigma^2_{\rm G\nu}} \right] \, 
{\rm exp} \left[ -\frac{\chi^2_\gamma}{2} \right] \, ,
\label{eq:likelihood_IC}
\end{equation}
where $\mathcal{P}(N_{\rm obs}|N_{\rm model})$ is the Poisson probability distribution 
of observing $N_{\rm obs}$ events, given the expected/predicted 
number of events $N_{\rm model}$. The quantity $N_{\rm model}$ is defined as 
$N_{\rm model} (m_{\rm DM}, \langle \sigma v \rangle) = 
\sum_i N^{\rm DM}_{\nu, i} (m_{\rm DM}, \langle \sigma v \rangle) + N^{\rm BG}_\nu$, 
where $N^{\rm DM}_\nu$ and $N^{\rm BG}_\nu$ correspond respectively to the numbers of signal and 
background (BG) events. Here the sum with index $i$ runs over \{{\sc Icecube}, {\sc Km3net/Arca}, {\sc PierreAuger}\}. 
Indeed, this approach effectively combines these three experiments as one composite detector,  
merging the three events recorded in {\sc Icecube}~\cite{IceCubeCollaborationSS:2025jbi} and the one in {\sc Km3net/Arca}~\cite{KM3NeT:2025npi}, representing in total four events detected.  

The number of DM induced neutrino events in an experiment is obtained as: 
\begin{equation}
N^{\rm DM}_\nu = t_{\rm obs} \, \int d\Omega \int dE_\nu \,\, \overline{A}_{\rm eff} (E_\nu) \, 
\, \frac{d\phi^{\rm DM}_{3\nu+3\bar\nu}}{dE_\nu d\Omega} \, ,
\label{eq:N_nu_DM} 
\end{equation}
where $\frac{d\phi^{\rm DM}_{3\nu+3\bar\nu}}{dE_\nu d\Omega}$ is given by 
Eq.~\eqref{eq:tot_DM_flux}, $t_{\rm obs}$ is the experimental operational time 
and $\overline{A}_{\rm eff} (E_\nu)$ is the energy-dependent average effective area 
of the experiment. Note that here $\overline{A}_{\rm eff} (E_\nu)$ is the 
flavor and neutrino-antineutrino averaged effective area. 
For {\sc Icecube} ($t_{\rm obs} = 12.6$ yrs) the effective area 
is obtained from \cite{IceCubeCollaborationSS:2025jbi, DVN/JHK49D_2025}, while for 
{\sc Km3netT}/{\sc Arca} ($t_{\rm obs} = 335$ days) and {\sc Pierre Auger} ($t_{\rm obs} \simeq 14.7$ yrs) 
it is obtained from \cite{KM3NeT:2025npi} and 
\cite{PierreAuger:2019ens}, respectively. 
In this approach, too, we smear the DM induced neutrino flux by 
an energy resolution of $\delta E / E \simeq 10^{0.1}$~\cite{DVN/JHK49D_2025}. 

The quantity $N^{\rm BG}_{\nu}$ in Eq.~\eqref{eq:likelihood_IC} 
represents the total number of events from the astrophysical backgrounds 
that potentially contribute to the number of events observed by the detectors. 
Such astrophysical neutrinos can originate from different sources, e.g., 
from the collision of ultra-high-energy cosmic-rays on the CMB as well as 
from active galactic nuclei (AGN), black-hole jets, gamma-ray bursts, 
newborn pulsars, etcetera (see e.g.~\cite{GRAND:2018iaj} for a mention of the different astrophysical contributions). 
Following \cite{Aloisio:2025nts}, here we do not assume any particular background model, 
but consider $N^{\rm BG}_{\nu} = N_{\rm obs}$.\footnote{Specifically we have $N^{\rm BG}_{\nu} = 4$ as mentioned above. Note that \cite{Aloisio:2025nts} adopts $N^{\rm BG}_{\nu} = 1$ instead, since their energy window of interest starts at 10 PeV and thus does not include the few-PeV events from 
{\sc Icecube}.} 

\medskip 

The exponential terms in Eq.~\eqref{eq:likelihood_IC} correspond 
to different gaussian penalty factors~\cite{Aloisio:2025nts}. 
The term $\chi^2_\nu$ is defined as: 
\begin{equation}
\chi^2_\nu(m_{\rm DM}, \langle \sigma v \rangle) = 
\sum_j \left( \frac{\phi_{\nu, j}}{\sigma_{\nu j}} \right)^2,
\end{equation}
where the index $j$ runs over the two high energy neutrino searches from 
\cite{IceCubeCollaborationSS:2025jbi} and \cite{Abbasi:2021qfz}, respectively. 
The quantity $\phi_{\nu, j}$ is the angle-averaged, DM-induced neutrino flux integrated over the energy range of the corresponding experiment, 
$\sim5\times10^6$ GeV -- $10^{11}$ GeV for the first one and 5 -- 100 PeV for the second one. 
The quantity $\sigma_{\nu j}$ is defined as $\sigma_{\nu j} = 0.5 \, \phi^{90\% {\rm UL}}$, 
where $\phi^{90\% {\rm UL}}$ is the angle averaged and energy 
integrated experimental upper limit on the neutrino flux (at 90\% C.L.). 
See \cite{Aloisio:2025nts} for further details. The second exponential term 
in Eq.~\eqref{eq:likelihood_IC} corresponds to the Galactic fractional 
DM contribution to the sky integrated neutrino flux (at $E_\nu = 1$ PeV) 
measured by {\sc Icecube} \cite{IceCube:2023ame}, with a relative statistical uncertainty 
of $\sigma_{\rm G\nu} \simeq 30\%$. It is also required that the 
fraction $f_{\rm G\nu}$ be consistent with zero
within this uncertainty \cite{Aloisio:2025nts}. 

The quantity $\chi^2_\gamma$ in the last exponential term 
in Eq.~\eqref{eq:likelihood_IC} is defined as~\cite{Aloisio:2025nts}:
\begin{equation}
\chi^2_\gamma(m_{\rm DM}, \langle \sigma v \rangle) = 
\sum_j \left( \frac{\phi^{\rm G}_{\gamma, j} (>E_j)}{\sigma_{\gamma j}} \right)^2
\end{equation}
where the sum runs over all 95\% C.L. upper limits set by different high energy 
gamma-ray experiments listed in \cite{CASA-MIA:1997tns, 
KASCADE:2005ynk, KASCADEGrande:2017vwf, TelescopeArray:2018rbt, 
PierreAuger:2025jwt, PierreAuger:2022uwd, PierreAuger:2024ayl, PierreAuger:2022aty, Fomin:2017ypo_EASMSU}. 
The uncertainty $\sigma_{\gamma j}$ in each case 
is taken to be half of the corresponding 95\% C.L. upper limit. The quantity 
$\phi^{\rm G}_{\gamma, j} (>E_j)$ represents the angle-averaged 
gamma-ray flux (integrated above the energy $E_j$) produced from the 
Galactic DM annihilation~\footnote{We provide a further detailed discussion 
in Sec.~\ref{sec:results} on such DM induced gamma-ray fluxes 
and the corresponding bounds on the UHDM annihilation 
obtained by comparing these fluxes with the above-mentioned 
observational upper limits from different high energy gamma-ray experiments.}.

We then define the test statistic (TS) as, 
\begin{numcases}{{\rm TS} (m_{\rm DM}, \langle \sigma v \rangle) =}
& 0 \hspace{10em} for \hspace{0.2em} $N_{\rm model} \leq N_{\rm obs}$ \nonumber\\
& - 2 {\rm ln} 
$\left( \frac{\mathcal{L}(m_{\rm DM}, \langle \sigma v \rangle)}
{\mathcal{L}(\langle \sigma v \rangle \rightarrow 0)} \right)$ 
\hspace{1.75em} for \hspace{0.2em} $N_{\rm model} > N_{\rm obs}$ 
\label{eq:TS_IC}
\end{numcases}
and with this we obtain one sided 95\% C.L. upper limit on $\langle \sigma v \rangle$ 
for a given $m_{\rm DM}$ by making TS = 2.71~\cite{Aloisio:2025nts}. 
The corresponding upper bounds obtained in this way 
are presented in Sec.~\ref{sec:results} in the $m_{\rm DM} - \langle \sigma v \rangle$ plane 
by the thin red solid curves.

\subsection{Next generation neutrino telescopes} 
\label{sec:NT_projections}

A number of next-generation high-energy neutrino telescopes are at different stages of advancement, ranging from the status of simple proposals in the literature to projects in the construction phase. 
Those with sensitivity to ultra-high energy neutrinos, i.e.~$E_\nu \gtrsim 10^7$ GeV, include the already mentioned {\sc Grand}~\cite{GRAND:2018iaj} as well as {\sc Icecube-Gen2}~\cite{IceCube:2019pna, IceCube-Gen2:2020qha}.
Among those with sensitivity to medium-high energy neutrinos 
(i.e.~$10^3\,{\rm GeV} \lesssim E_\nu \lesssim 10^7$ GeV) let us cite {\sc P-One}~\cite{P-ONE:2020ljt}, {\sc Trident}~\cite{TRIDENT:2022hql, Shao:2025gyx} 
and {\sc Baikal-Hunt}~\cite{CHEN2026171374}.

In this work we will restrict to {\sc Grand}, {\sc Icecube-Gen2}, {\sc P-One} and {\sc Trident}, and we will determine the projections of their sensitivity to SHDM annihilations, in the usual $m_{\rm DM} - \langle \sigma v \rangle$ plane.  
For each experiment we consider different observation times, detailed below. For all experiments we smear 
the predicted neutrino flux with an energy resolution of $\delta E / E \simeq 10^{0.1}$, which, as already mentioned above in the {\sc Icecube} case, is typical for these types of instruments~\cite{Aguilar:2021uzt, Fiorillo:2023clw} (see also \cite{Arguelles:2019ouk, IceCube:2020wum, IceCube:2013dkx, GRAND:2018iaj, Desai:2023zsb}). 
We now move to discuss some details of these telescopes.

\begin{itemize}[leftmargin=*]

\item[$\circ$] \textbf{\textsc{Icecube-Gen2}}.~The next-generation of the {\sc Icecube} neutrino observatory in Antarctica will be a substantial expansion to the current observatory, reaching sensitivity to neutrino energies exceeding $10^7$ GeV. It is planned to be operated in the observational zenith band $-0.17 < {\rm cos}(\theta_Z) < 1$, i.e.~$0^\circ \lesssim \theta_Z \lesssim 100^\circ$, like the current {\sc Icecube} instrument~\cite{BalagopalV:2017aan, vanSanten:2017chb, IceCube-Gen2:2020qha}.
Readers are referred to \cite{IceCube:2019pna, IceCube-Gen2:2020qha} for more instrumental details of {\sc Icecube-Gen2}. 

The number of DM induced events 
$N^{\rm DM}_\nu$ in this telescope is computed using Eq.~\eqref{eq:N_nu_DM} for an 
observation time $t_{\rm obs} = 5$ years. 
The (flavor and neutrino-antineutrino averaged) effective area of the telescope is estimated as 
\cite{Chianese:2021htv, Das:2024bed}: 
\begin{equation}
\overline{A}_{\rm eff} (E_\nu) = \frac{2.44 \, E_\nu}{4\pi \, {\rm ln(10)} \, 
S(E_\nu) \, t_{\rm obs}} \, .
\label{eq:A_eff}
\end{equation}
Here $S(E_\nu)$ is the 90\% C.L. flux sensitivity 
(corresponding to all flavors and $\nu+\bar{\nu}$) and is obtained from \cite{IceCube:2019pna}, for a 5 years of run time. 
Concerning the observable astrophysical backgrounds at {\sc Icecube-Gen2}, we consider 3 events per year (see \cite{Fiorillo:2023clw}), which corresponds to 
$N^{\rm BG}_\nu = 15$ events after 5 years of observation. 

\item[$\circ$] \textbf{\textsc{Grand}}.~The Giant Radio Array for Neutrino Detection ({\sc Grand}) is an upcoming observatory of ultra-high energy cosmic rays, gamma rays and neutrinos with energies exceeding $10^8$ GeV. It is planned to be located at 
latitude $43^\circ$ North and to operate in the observational 
zenith band $-0.087 \lesssim {\rm cos}(\theta_Z) \lesssim 0.087$, i.e.~$85^\circ \lesssim \theta_z \lesssim 95^\circ$. 
More instrumental details of this experiment can be obtained from \cite{GRAND:2018iaj}. 

We consider here the upgraded version of {\sc Grand} (with 200 thousand antennas) and 
compute the number of DM induced events $N^{\rm DM}_\nu$ using Eq.~\eqref{eq:N_nu_DM}, for an observation time $t_{\rm obs} = 3$ years. The average effective area 
$\overline{A}_{\rm eff} (E_\nu)$ of the telescope is estimated 
using Eq.~(\ref{eq:A_eff}). The 90\% C.L. flux sensitivity 
$S(E_\nu)$ (for all flavors and $\nu+\bar{\nu}$) 
corresponding to 3 years of observation is taken from \cite{GRAND:2018iaj}. 
In the same spirit as {\sc Icecube-Gen2}, for {\sc Grand(200k)} 
we assume 2 background events per year of observation, 
which corresponds to $N^{\rm BG}_\nu = 6$ events over the whole observation time. 

\item[$\circ$] \textbf{\textsc{P-One}}.~The Pacific Ocean Neutrino Experiment ({\sc P-One}) is a proposed high-energy neutrino telescope to be installed within the deep Pacific Ocean 
underwater infrastructure of Ocean Networks Canada near Victoria, British Columbia \cite{P-ONE:2020ljt}.  
Its planned sensitivity spans over the energy range 
$10^3 \ {\rm GeV} \lesssim E_\nu \lesssim 10^7 \ {\rm GeV}$.  

Like for the other experiments, we compute the number of predicted DM events using eq.~\eqref{eq:N_nu_DM} 
(considering the differential flux of one flavor of neutrinos), assuming here an observation time of 10 years and integrating over an energy range between $\sim 4\times10^4$ GeV (i.e.~covering the {\sc Icecube}-HESE data~\cite{IceCube:2020wum}) and $E^{\rm max}_\nu = m_{\rm DM}$ \cite{Chianese:2021htv}. 
The effective area $A^{\nu_\mu}_{\rm eff}$ (for muon neutrinos) is taken from \cite{P-ONE:2020ljt}, for the horizontal zenith band $-0.5 < {\rm cos}(\theta_Z) < 0.5$, i.e.~$60^\circ \lesssim \theta_z \lesssim 120^\circ$.
Concerning the astrophysical background, for this experiment we adopt the model (taken from \cite{IceCube:2020wum}) based on AGN emission \cite{Fang:2017zjf}. 
This emission is consistent with the existing {\sc Icecube}-HESE neutrino data 
(see \cite{IceCube:2020wum}) shown in Fig.~\ref{fig:DM_fluxes} and falls inside the sensitivity range of {\sc P-One}. 
The number of predicted background events is computed exactly like the DM-induced one, 
i.e.~via eq.~\eqref{eq:N_nu_DM} in which we just 
insert the differential flux per flavor of neutrinos $\left(\frac{d\phi^{\rm BG}_{\nu}}{dE_\nu d\Omega}\right)$ produced by adopted background model, keeping the same $t_{\rm obs}$ and effective area.    

\item[$\circ$] \textbf{\textsc{Trident}}.~The TRopIcal DEep-sea Neutrino Telescope ({\sc Trident}) is 
an upcoming high-energy neutrino experiment located in the north-eastern region of the South China Sea, in the western Pacific Ocean. It will operate over the same energy range as {\sc P-One} 
($10^3 \, {\rm GeV} \lesssim E_\nu \lesssim 10^7 \, {\rm GeV}$). 
The instrumental details can be 
obtained from \cite{TRIDENT:2022hql, Shao:2025gyx}. 

Since {\sc Trident} probes a similar energy range as {\sc P-One}, 
for this telescope, too, we consider the same above-mentioned astrophysical background model. The number of predicted events (induced by DM or the astrophysical background) 
for this experiment is obtained in the same way discussed for {\sc P-One} (for an observation time $t_{\rm obs} = 10$ years). 
The effective area (for muon neutrinos) is obtained from \cite{TRIDENT:2022hql}. We consider the zenith band $0.2 < {\rm cos}(\theta_Z) < 1$, i.e.~$0^\circ \lesssim \theta_z \lesssim 80^\circ$. 

\end{itemize}

The flux sensitivities $S(E_\nu)$ for these four future telescopes are shown in Fig.~\ref{fig:DM_fluxes}, with different dotted curves.  
For {\sc P-One} and {\sc Trident}, for which we directly have the effective areas from \cite{P-ONE:2020ljt} and \cite{TRIDENT:2022hql} respectively, 
we compute the flux sensitivities by just inverting the conversion formula in Eq.~\eqref{eq:A_eff}.  

\medskip

For each of these upcoming telescopes we compute the sensitivities to SHDM annihilation signals adopting a statistical approach similar to those used e.g. in \cite{Chianese:2021htv, Das:2024bed}), 
which is again based on the Poisson likelihood method similar to the one 
described in Sec.~\ref{sec:IceCube_limit}. Here we define the test-statistic (TS) as: 
\begin{numcases}{\rm TS =}
& 0 \hspace{11.5em} for \hspace{0.2em} $N_{\rm model} \leq N_{\rm obs}$ \nonumber\\[1mm]
&  - 2 {\rm ln} $\displaystyle \left( \frac{\mathcal{P}(N_{\rm obs}|N_{\rm model})}{\mathcal{P}(N_{\rm obs}|N_{\rm obs})} \right)$ \hspace{1em} for \hspace{0.2em} $N_{\rm model} > N_{\rm obs}$ ,
\label{eq:uth}
\end{numcases}
with $N_{\rm model} (m_{\rm DM}, \langle \sigma v \rangle) = 
N^{\rm DM}_\nu (m_{\rm DM}, \langle \sigma v \rangle) + N^{\rm BG}_\nu$ 
as the total number of events from DM and the astrophysical background. 
For a given DM mass we determine the 95\% C.L. projected upper limit on 
$\langle \sigma v \rangle$ for which the test statistic TS = 2.71, 
considering the number of observed events $N_{\rm obs} = N^{\rm BG}_\nu$.\footnote{We checked that, using this method, we obtain a projected sensitivity on the lifetime of heavy decaying DM (DM $\rightarrow$ $\nu \bar{\nu}$) in {\sc Icecube-Gen2} (10 yrs) that is consistent with the result presented in \cite{Fiorillo:2023clw}.}

\begin{figure*}[h]
\vspace{0.7cm}
\hspace{-1.8cm}
\begin{minipage}{0.6\textwidth}
\includegraphics[width=\textwidth]{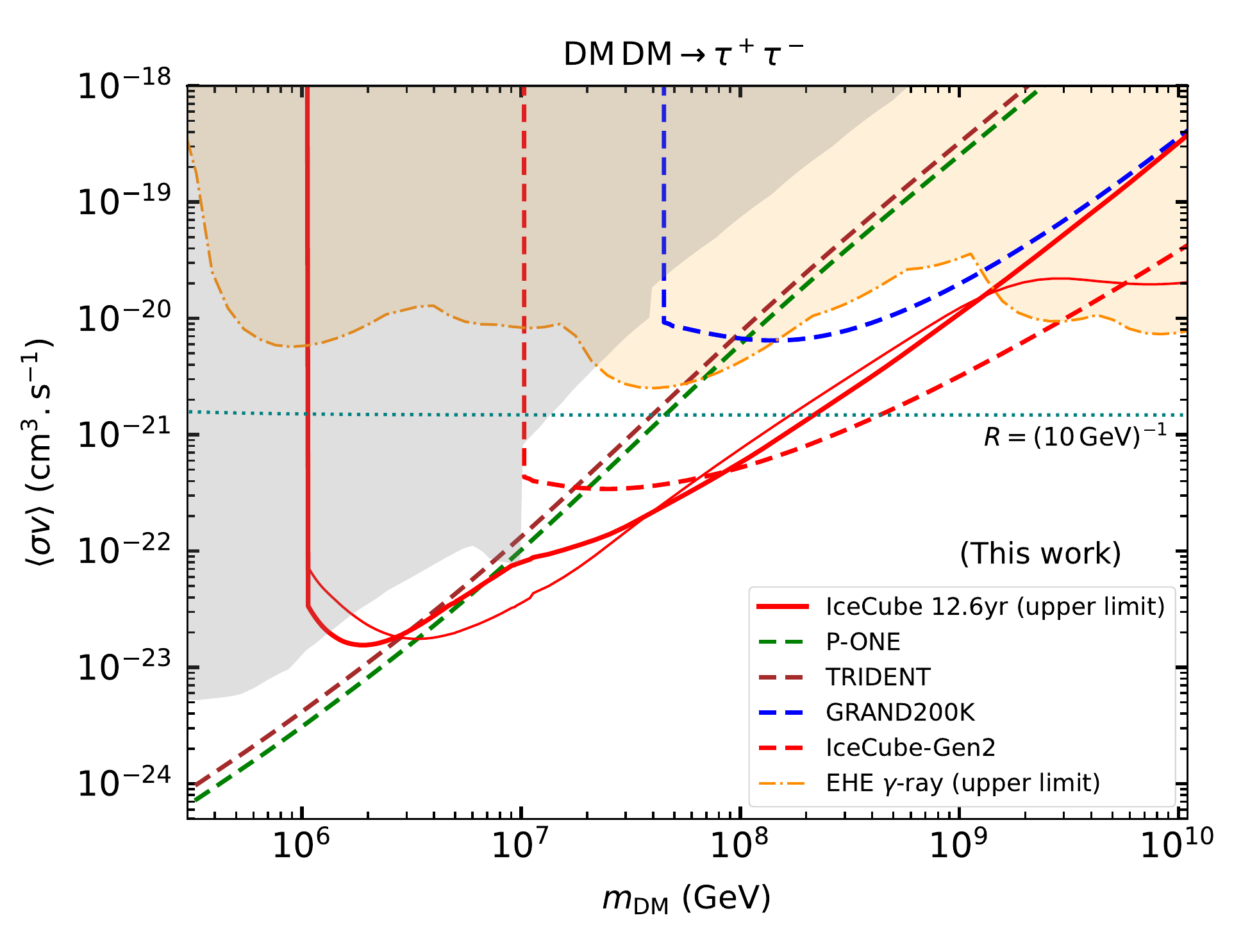}
\end{minipage}
\hspace{-3mm}
\begin{minipage}{0.6\textwidth}
\includegraphics[width=\textwidth]{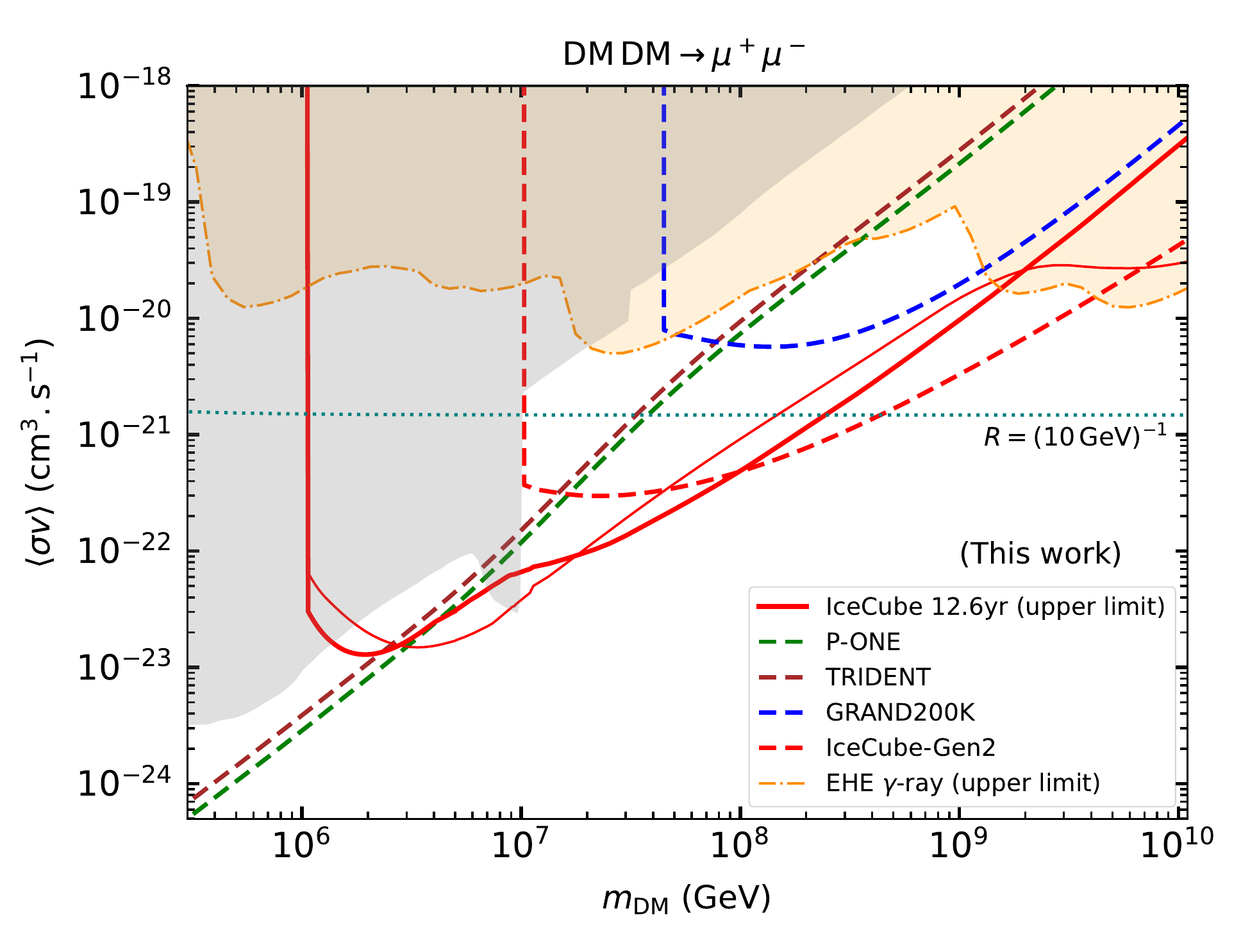}
\end{minipage}
\begin{minipage}{0.6\textwidth}
\hspace{-4.8em} \includegraphics[width=\textwidth]{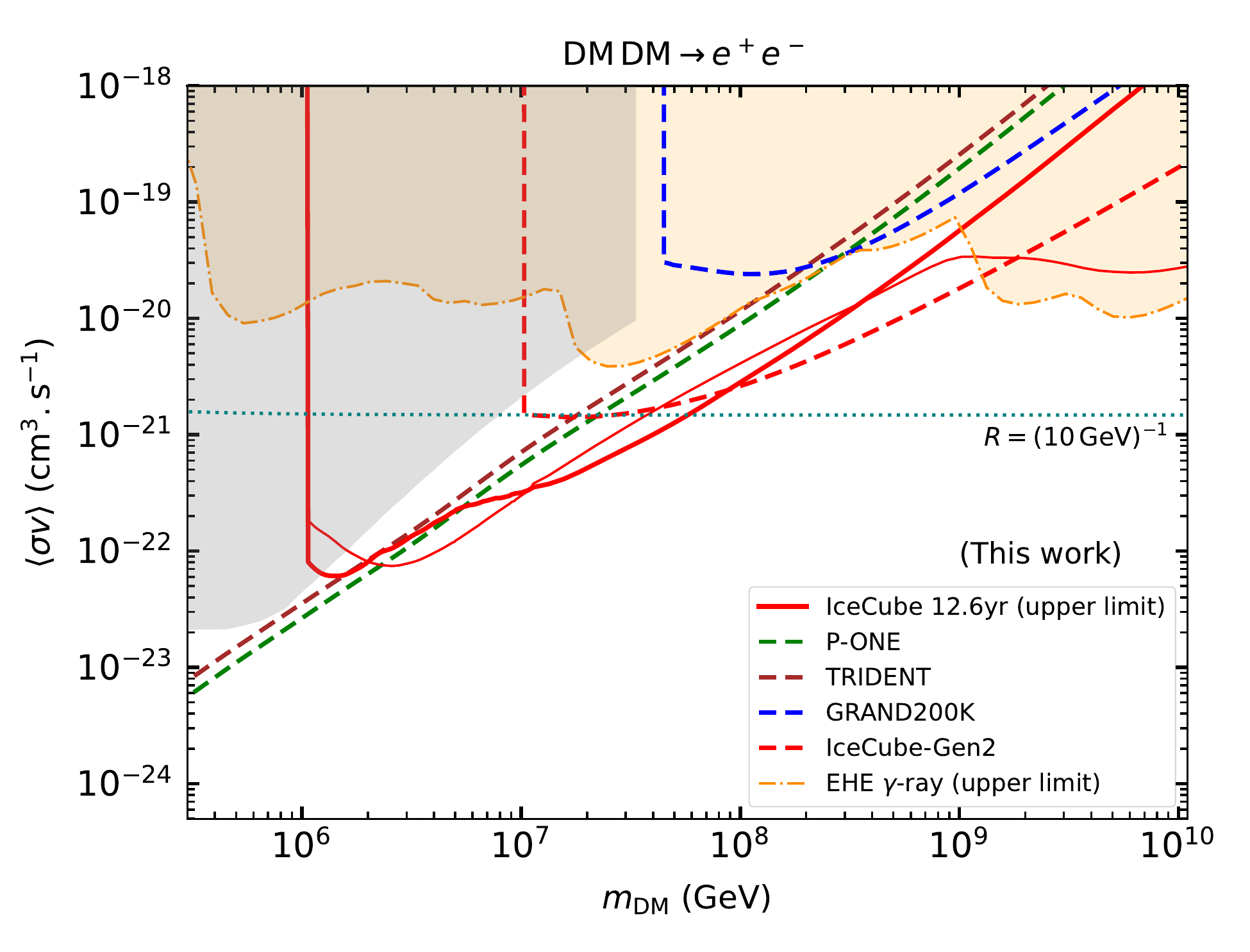}
\end{minipage}
\hspace{-5.2em}
\begin{minipage}{0.6\textwidth}
\includegraphics[width=\textwidth]{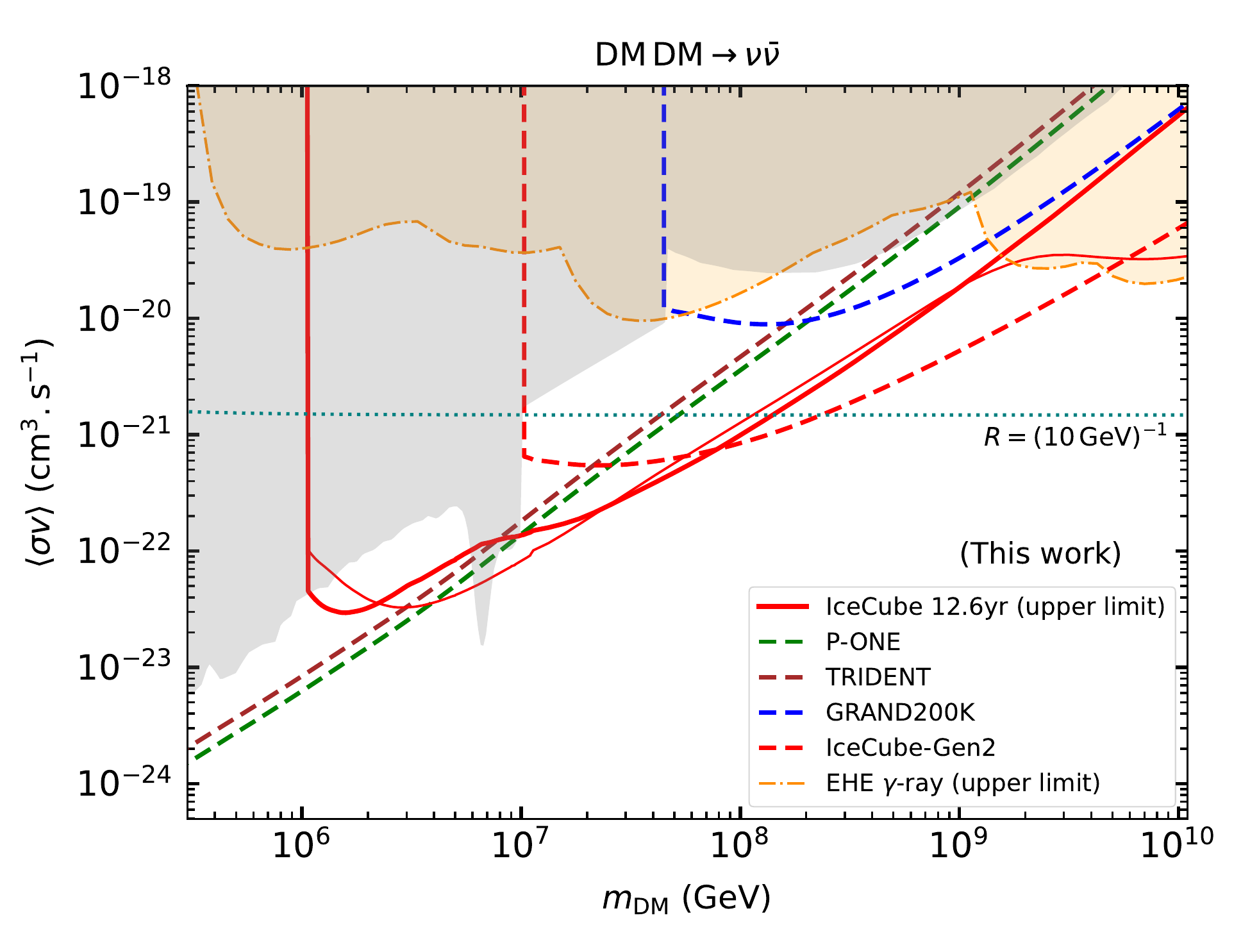}
\end{minipage}
\caption{\em {\bfseries Upper bounds and sensitivity projections} on $\langle \sigma v \rangle$ obtained using neutrino telescopes for SHDM annihilation into different 2-body leptonic channels, as a function of the DM mass. 
The upper bounds (solid red curves) are obtained using the recent 
{\sc Icecube} search with 12.6 years of observation 
\cite{IceCubeCollaborationSS:2025jbi, DVN/JHK49D_2025}. 
The thick and thin red solid curves correspond to the two approaches 
`Approach I' and `Approach II', respectively (described in Sec.~\ref{sec:IceCube_limit}). 
The projections for upcoming high energy neutrino telescopes 
{\sc Icecube-Gen2} ($t_{\rm obs} = 5$ yrs), 
{\sc Grand200k} ($t_{\rm obs} = 3$ yrs), 
{\sc P-one} ($t_{\rm obs} = 10$ yrs) and 
{\sc Trident} ($t_{\rm obs} = 10$ yrs) 
are shown by black, blue, green and brown dashed curves, respectively. 
For each channel, the existing upper bound, indicated by the gray shaded area, 
is obtained as a convolution of the previous upper limits available in the literature  
\cite{LHAASO:2024upb, Boehm:2025qro, Acharyya:2023ptu, VERITAS:2024usn, 
IceCube:2022clp, Guepin:2021ljb, Hiroshima:2025jyz}. 
For each channel, the bound obtained here using the observational upper limits from 
different high energy gamma-ray experiments \cite{CASA-MIA:1997tns, KASCADE:2005ynk, KASCADEGrande:2017vwf, TelescopeArray:2018rbt, PierreAuger:2025jwt, PierreAuger:2022uwd, 
PierreAuger:2024ayl, PierreAuger:2022aty, Fomin:2017ypo_EASMSU} is 
shown by the 
thin orange dashed-dotted curve.  The composite unitarity bound (the cyan dotted line) 
is shown for reference considering a size of the DM particle 
$R = (10 \, {\rm GeV})^{-1}$ and the reference DM relative velocity 
$v_{\rm rel}=300$ km/s.} 
\label{fig:sv_mx_leptonic}
\end{figure*}

\section{Results and discussion} 
\label{sec:results} 

In this section we present the upper limits and sensitivity projections obtained on the annihilating SHDM parameter space 
from high-energy neutrino telescope observations. In addition, we also 
present the upper bounds obtained from high energy $\gamma$-ray upper limits. 
And we compare these bounds and projections with other existing limits on SHDM annihilation. 

\subsection{Bounds and projections on SHDM from high energy neutrino telescopes} 
\label{sec:NT_bounds_projs}

\begin{figure*}[p]
\hspace{-1.8cm}
\begin{minipage}{0.6\textwidth}
\includegraphics[width=\textwidth]{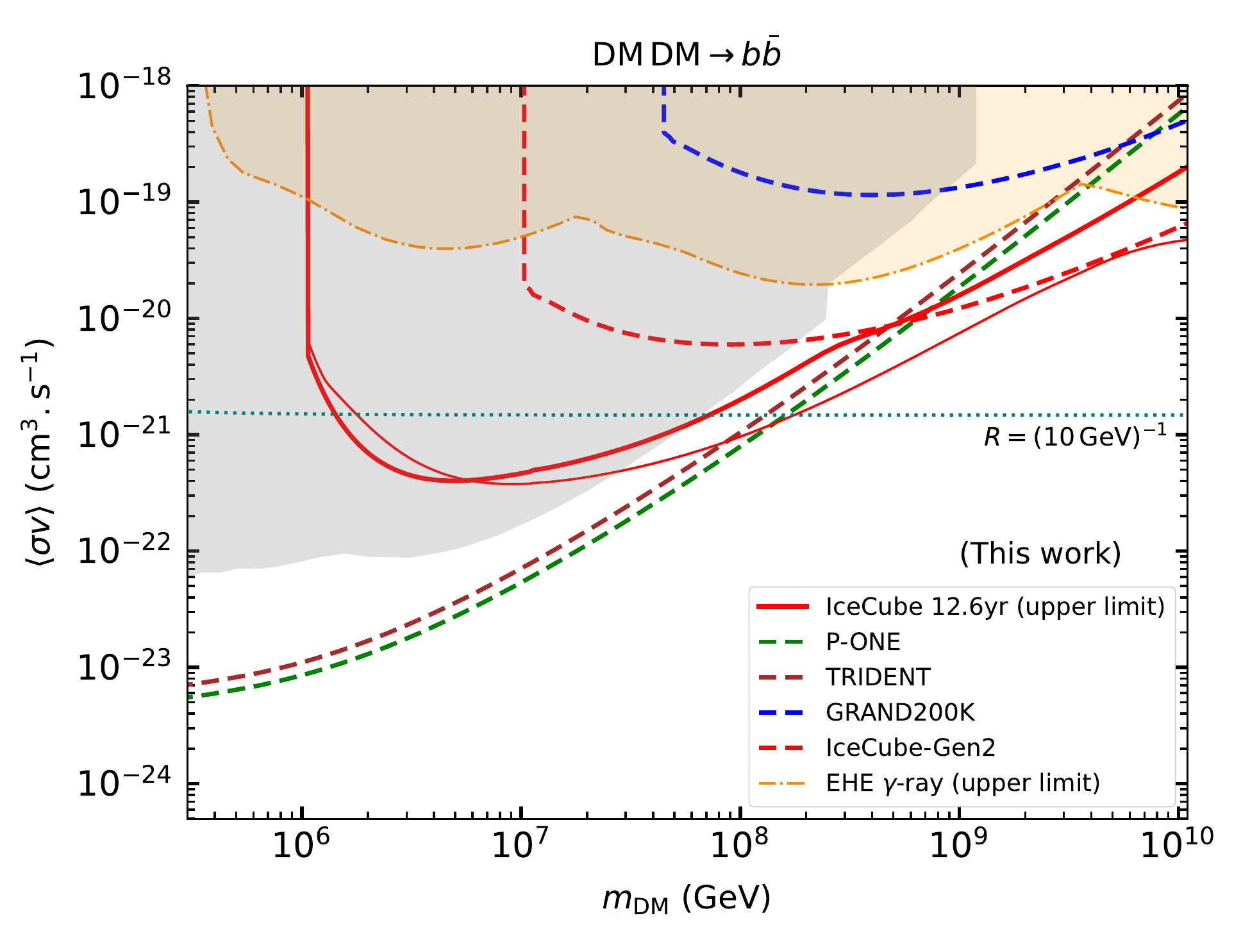}
\end{minipage}
\hspace{-3mm}
\begin{minipage}{0.6\textwidth}
\includegraphics[width=\textwidth]{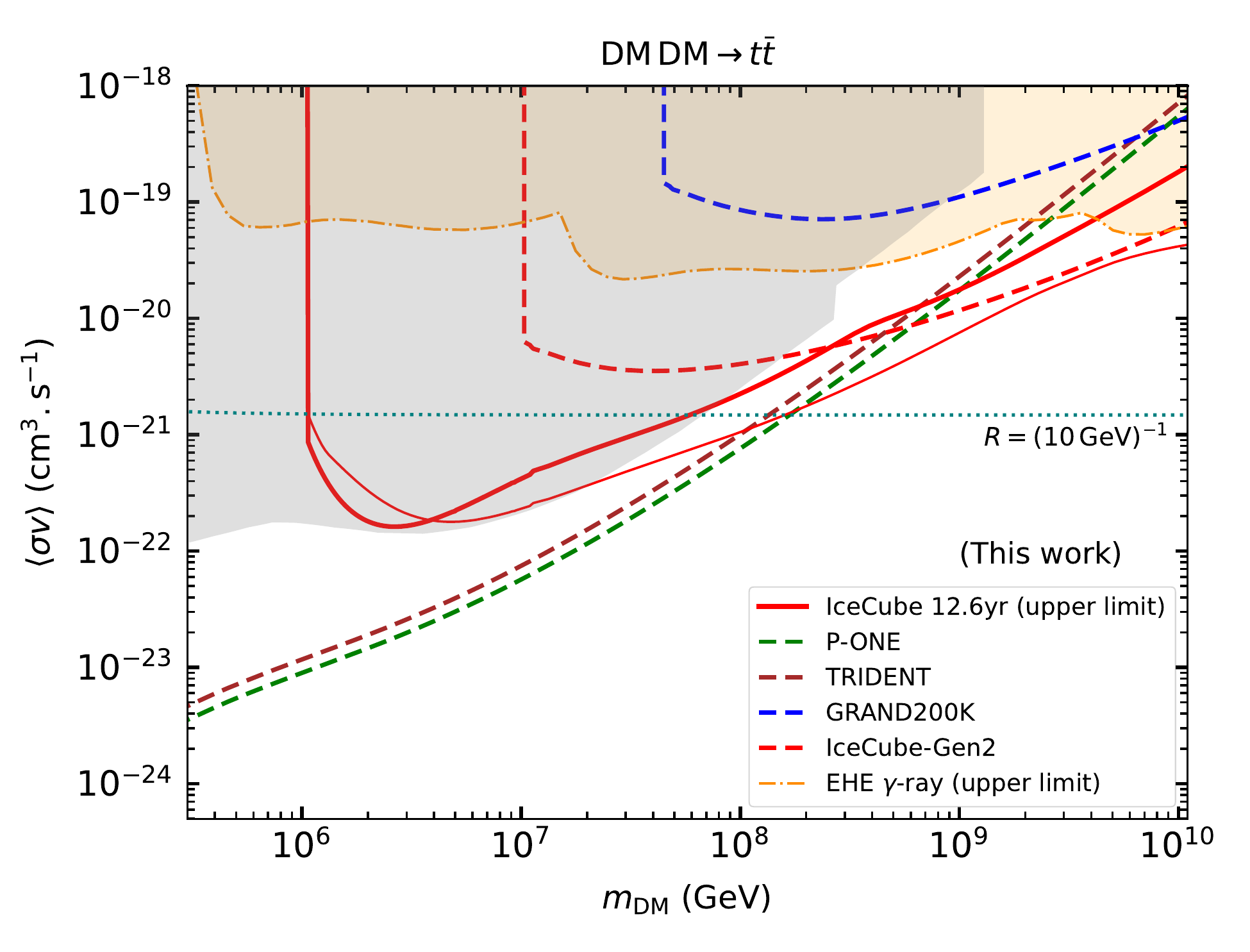}
\end{minipage}
\begin{minipage}{0.6\textwidth}
\hspace{-4.8em} \includegraphics[width=\textwidth]{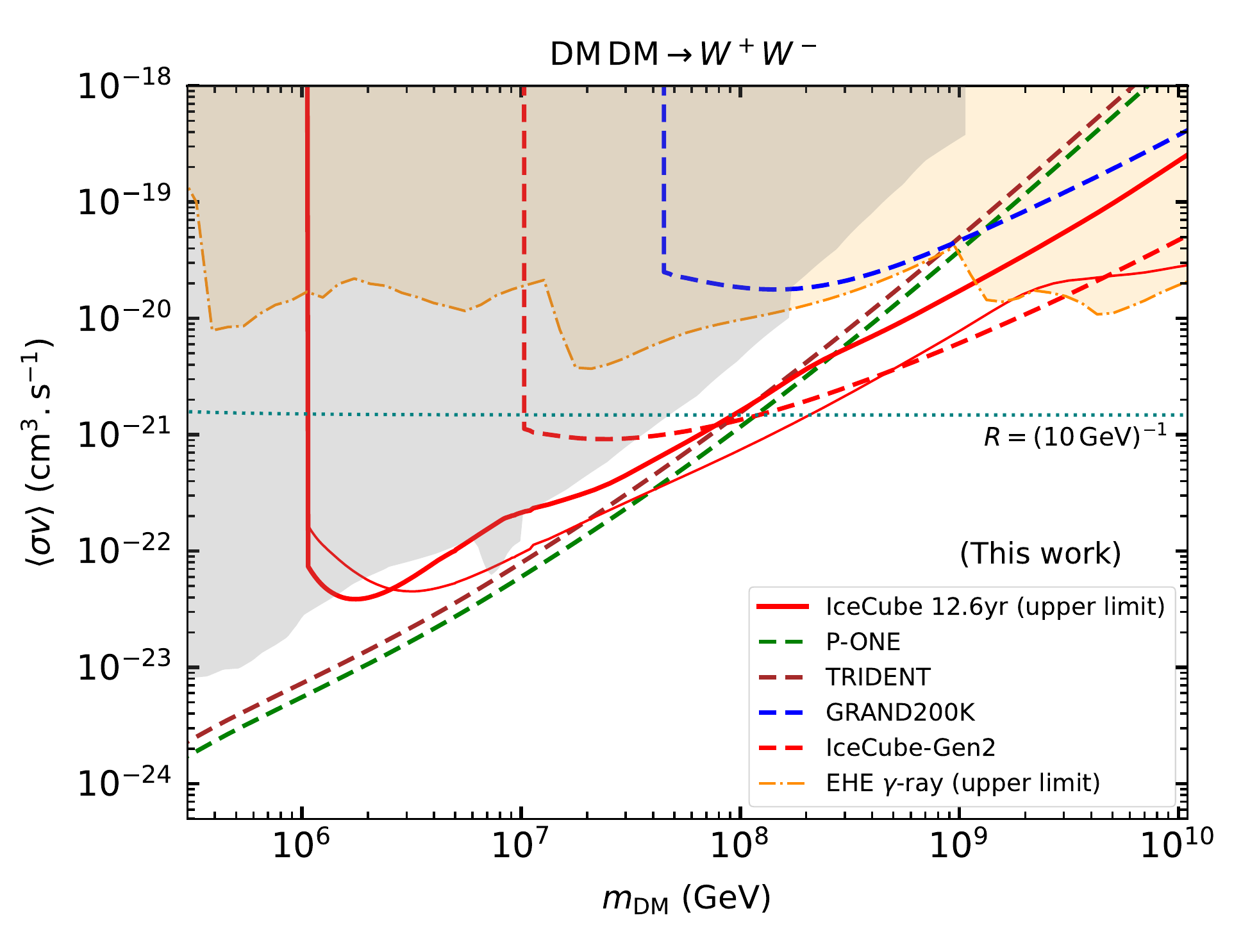}
\end{minipage}
\hspace{-5.2em}
\begin{minipage}{0.6\textwidth}
\includegraphics[width=\textwidth]{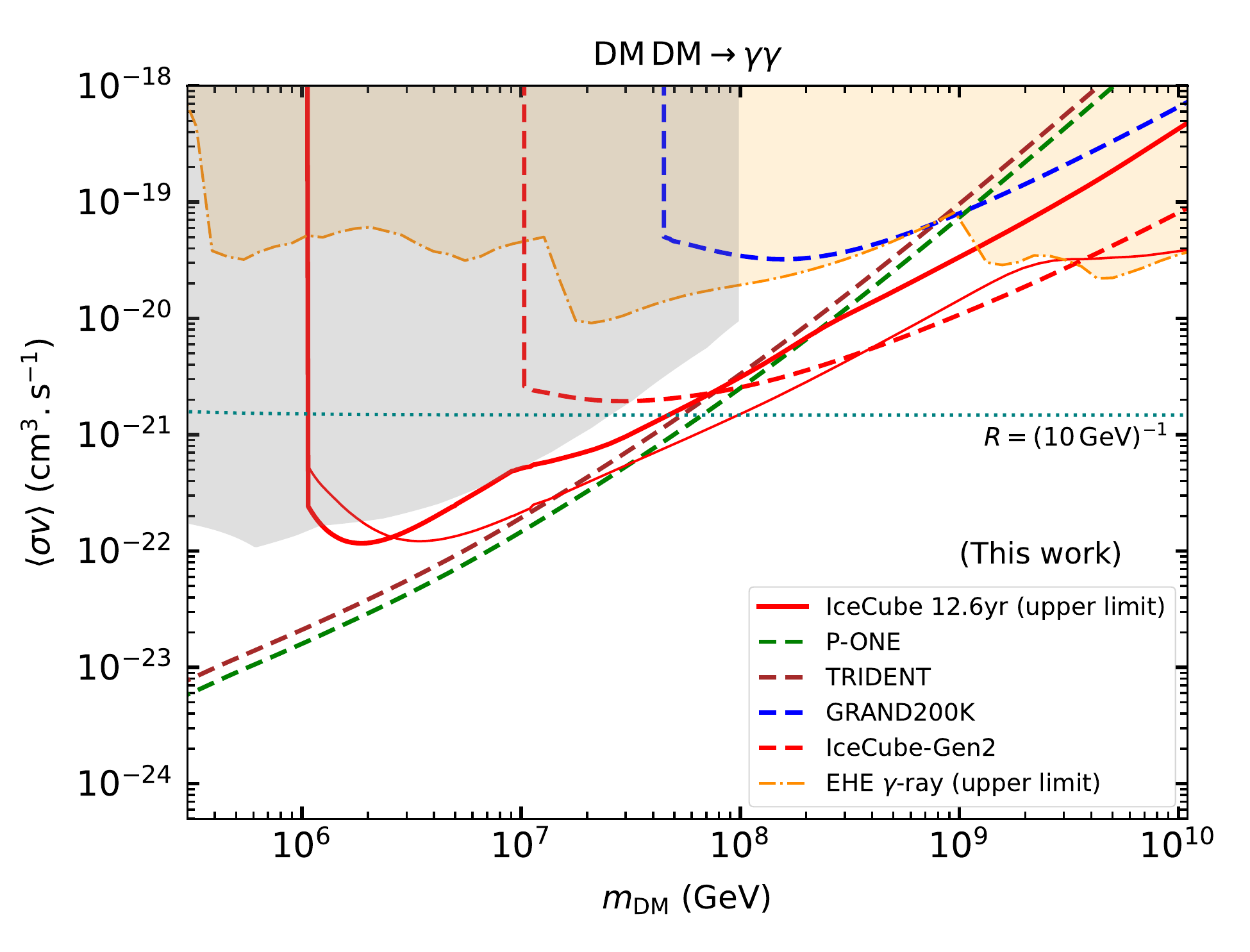}
\end{minipage}
\begin{minipage}{0.6\textwidth}
\hspace{-4.8em} \includegraphics[width=\textwidth]{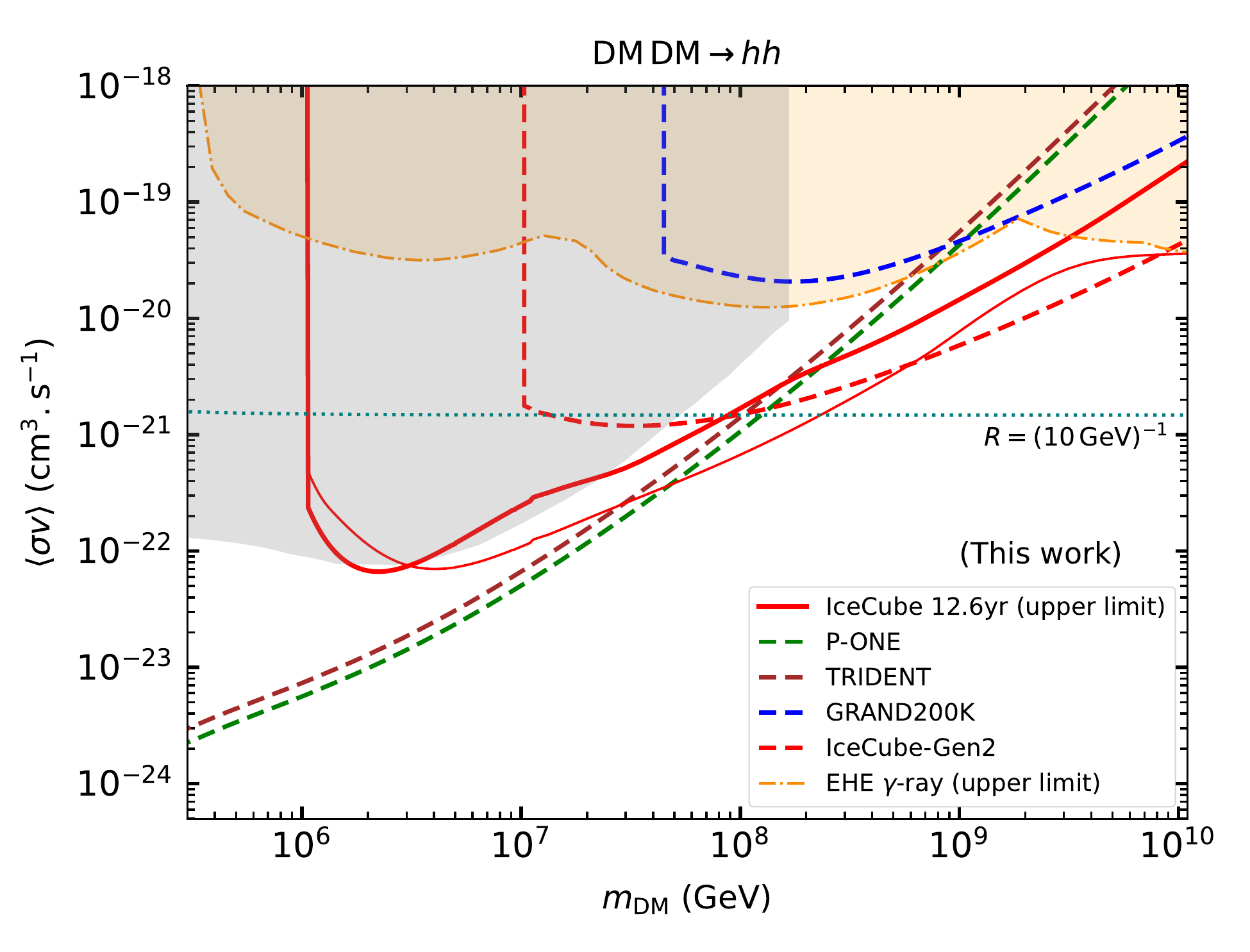}
\end{minipage}
\hspace{-5.2em}
\begin{minipage}{0.6\textwidth}
\includegraphics[width=\textwidth]{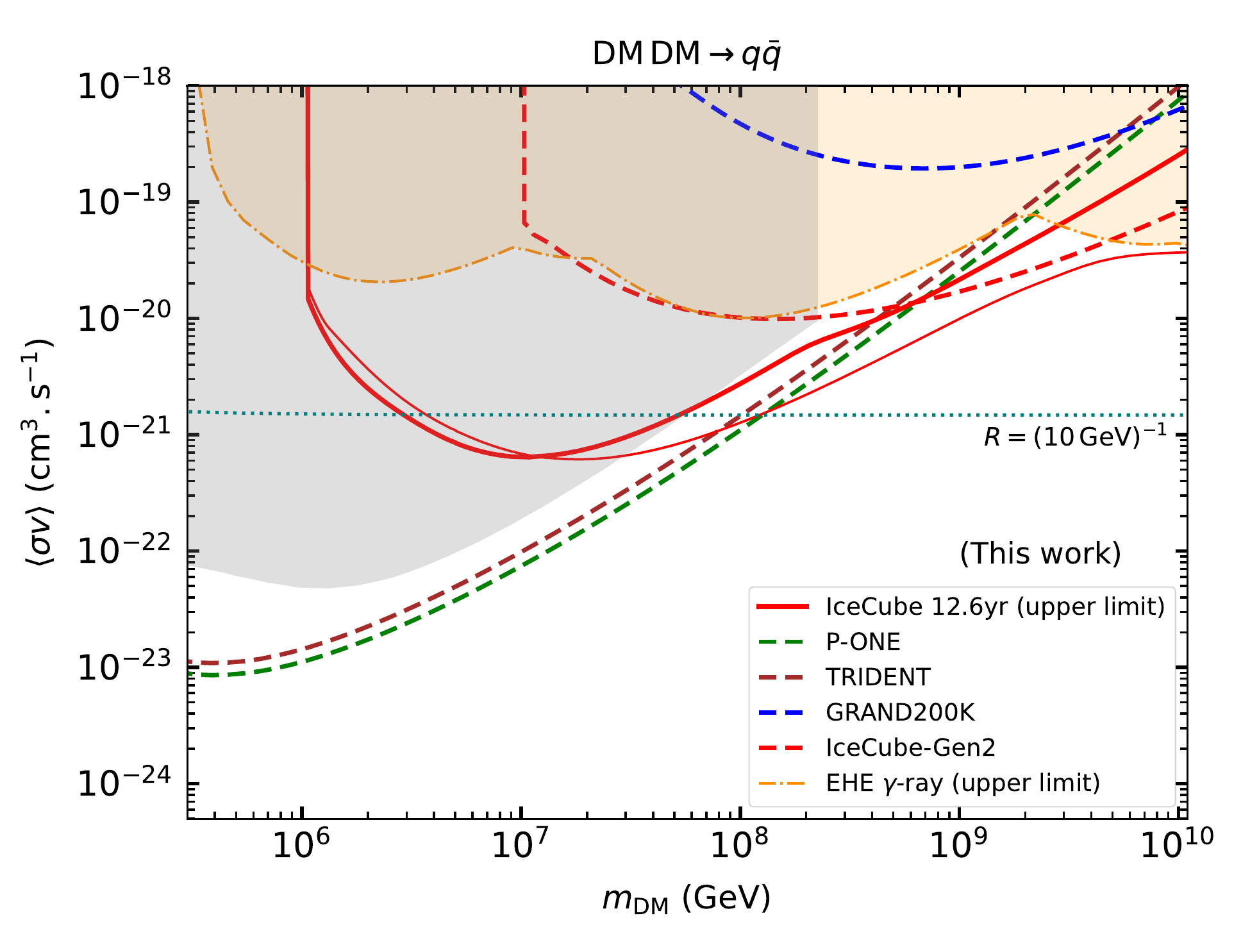}
\end{minipage}
\caption{\em Similar to Fig.~\ref{fig:sv_mx_leptonic}, but for the 
considered 2-body non-leptonic annihilation channels.} 
\label{fig:sv_mx_others_2body}
\end{figure*}

\begin{figure*}[!t]
\hspace{-1.8cm}
\begin{minipage}{0.6\textwidth}
\includegraphics[width=\textwidth]{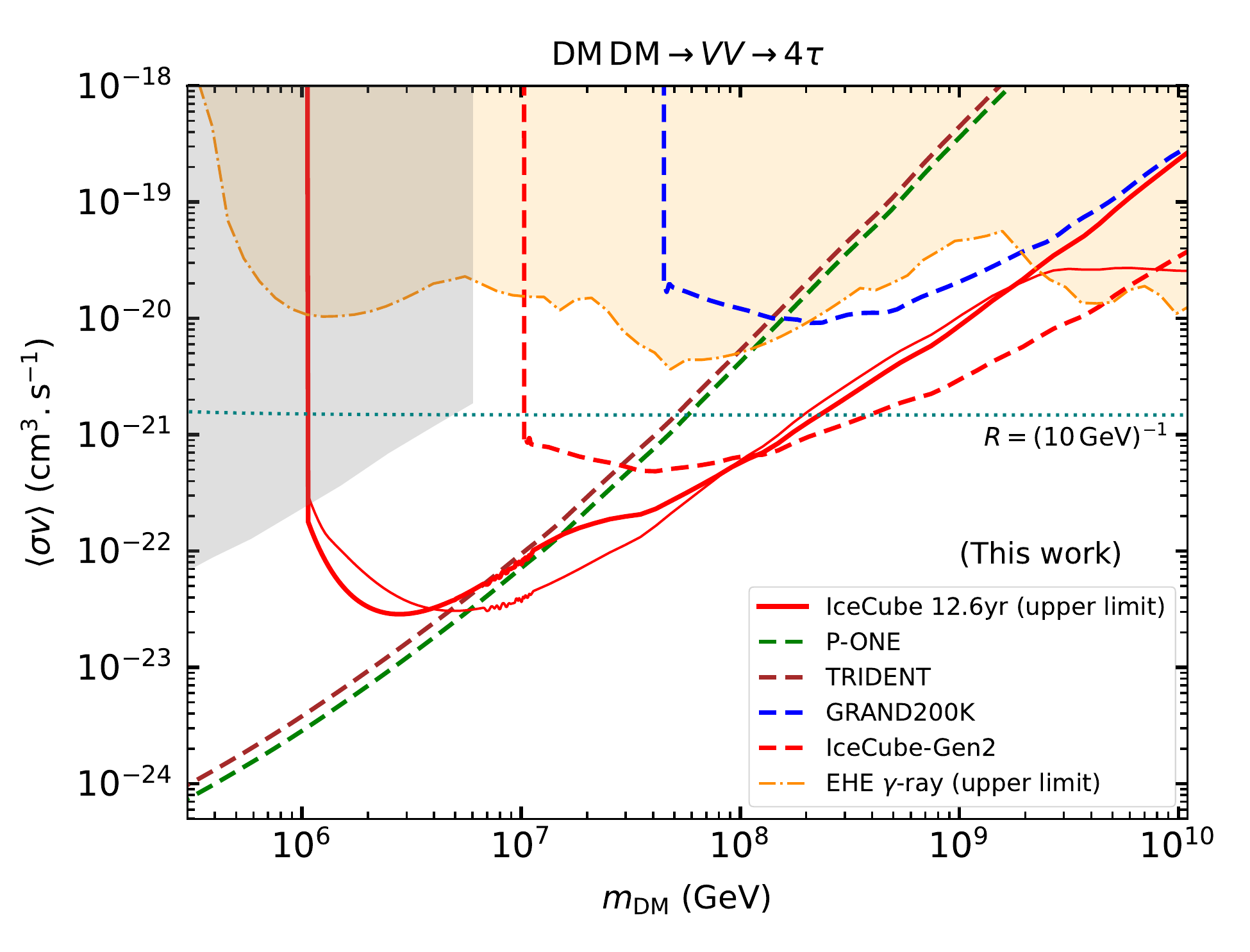}
\end{minipage}
\hspace{-3mm}
\begin{minipage}{0.6\textwidth}
\includegraphics[width=\textwidth]{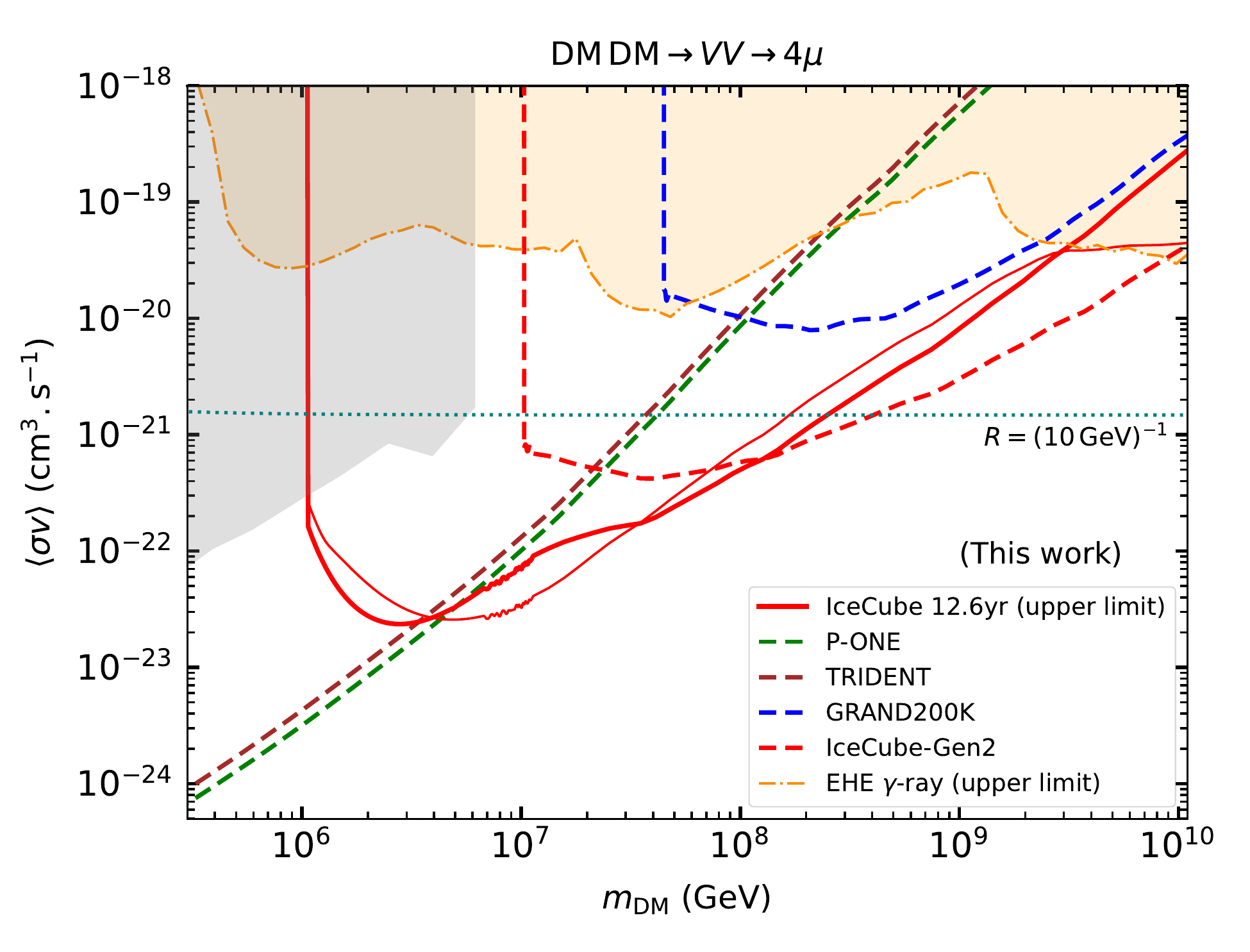}
\end{minipage}
\begin{minipage}{0.6\textwidth}
\hspace{-1.8cm} \includegraphics[width=\textwidth]{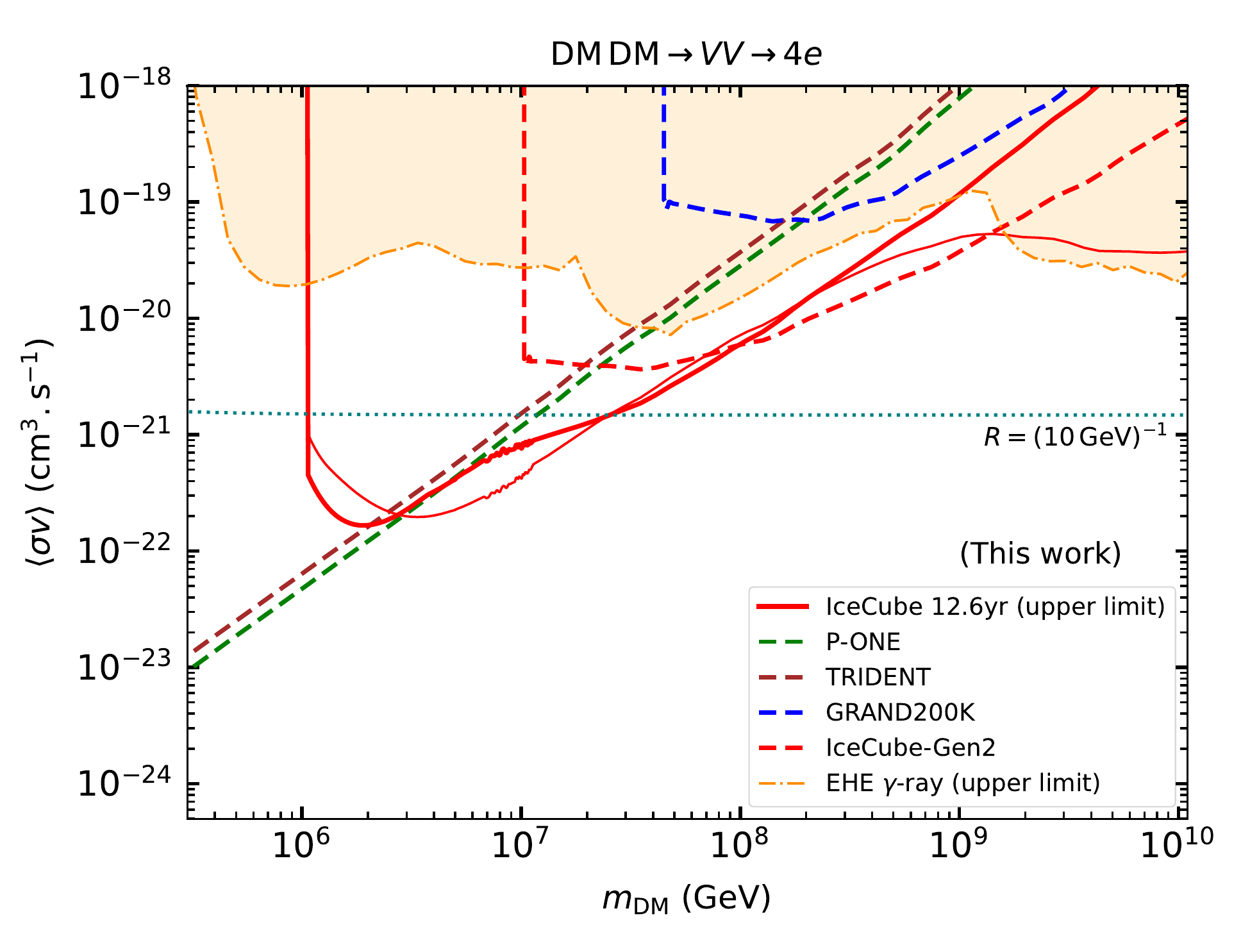}
\end{minipage}
\hspace{-3mm}
\begin{minipage}{0.4\textwidth}
\caption{\em Similar to Figs.~\ref{fig:sv_mx_leptonic} and \ref{fig:sv_mx_others_2body}, 
but for 4-body leptonic annihilation channels. 
For these cases, the previously existing bounds are 
taken from \cite{ANTARES:2022aoa} (however this bound is not available for the $4e$ channel).
\label{fig:sv_mx_4body}}
\end{minipage} 
\end{figure*}

In Figs.~\ref{fig:sv_mx_leptonic}, \ref{fig:sv_mx_others_2body} and \ref{fig:sv_mx_4body} 
show the limits and projections in the usual $m_{\rm DM} - \langle \sigma v \rangle$ plane, considering  annihilations into 2-body leptonic, non-leptonic and 4-body leptonic channels, respectively. In these figures we consider 
the canonical NFW DM profile as a reference DM profile 
and the value of the cosmological boost parameter (see Sec.~\ref{sec:DM_flux}) is fixed to
$\xi = 1$. We will discuss later the effects of the variation of these assumptions. 
For a given neutrino telescope, the cut in the limit/projection at the lowest DM mass 
$m^{\rm threshold}_{\rm DM}$ corresponds to $E^{\rm threshold}_\nu$, the lowest available energy for 
the effective area of that telescope. 

\medskip

In each of the plots in Figs.~\ref{fig:sv_mx_leptonic}, \ref{fig:sv_mx_others_2body} 
and \ref{fig:sv_mx_4body}, the two red solid curves show the upper bounds 
obtained using the recent {\sc Icecube} search with 12.6 years of observation 
\cite{IceCubeCollaborationSS:2025jbi, DVN/JHK49D_2025}. The thick and the thin 
red curves are the upper bounds obtained using `Approach I' and `Approach II', 
respectively, described in section~\ref{sec:IceCube_limit}. 
While `Approach I' is a straightforward method to obtain the upper bound on 
$\langle \sigma v \rangle$ by comparing directly the DM induced neutrino 
flux with the experimental upper limit on the observable diffuse neutrino flux, 
`Approach II' provides such an upper bound on DM annihilation using a statistical 
approach and taking the astrophysical background neutrino flux into account. 
The two constraints are quite similar, although the one based on `Approach II' often more stringent for some channels and in some mass ranges: this is mainly due to the inclusion of the astrophysical background. 
The additional improvement 
of the bounds under `Approach II' 
for $m_{\rm DM} \gtrsim 10^9\,{\rm GeV}$ (see e.g. Fig.~\ref{fig:sv_mx_leptonic}) 
is due to the consideration of the existing limits 
from high-energy gamma-ray 
experiments as discussed in Sec.~\ref{sec:Approach_2} (see also \cite{Aloisio:2025nts}). 
On the other hand, the weakening of the bound under `Approach I' 
for $m_{\rm DM} \lesssim 3\times10^7\,{\rm GeV}$ is related to the 
weakening of the {\sc Icecube} upper limit for $E_\nu \lesssim 3\times10^7$ GeV (see Fig.~\ref{fig:DM_fluxes}). 
For the hadronic annihilation channels (like, e.g., $b\bar{b}$), 
the bounds obtained with `Approach II' show a further 
improvement (for $10^7\,{\rm GeV} \lesssim m_{\rm DM} \lesssim 10^9\,{\rm GeV}$) 
with respect to those obtained with `Approach I' (see Fig.~\ref{fig:sv_mx_others_2body}). 
This is mainly because these hadronic annihilation channels give rise to a differential 
neutrino flux that has a significant contribution at lower energies making 
the energy spectrum of the flux comparatively flatter 
(see Fig.~\ref{fig:DM_fluxes}). Such a contribution at lower energies 
arises from the electroweak cascades of these hadronic final states, 
see, e.g., \cite{Bauer:2020jay}. 
This helps to increase the total signal count (according to Eq.~\ref{eq:N_nu_DM}) 
when the differential flux is convolved with the effective area and 
integrated over the observable energy range of the telescope and thus 
helps in improving the corresponding bounds on DM. 

\medskip

In figs.~\ref{fig:sv_mx_leptonic}, \ref{fig:sv_mx_others_2body} 
and \ref{fig:sv_mx_4body}, we  show the prospects of the 
upcoming high-energy neutrino telescopes 
{\sc P-one}, {\sc Trident}, {\sc Grand(200k)} and {\sc Icecube-Gen2} by 
green, brown, blue and black dashed curves, respectively. 
For each telescope, the 95\% C.L. projected upper limit is obtained 
using the methodology described in Sec.~\ref{sec:NT_projections}. 
As one can see from these figures, the sensitivities of the different telescopes are nicely complementary: while the extremely 
high-energy telescopes such as {\sc Icecube-Gen2} are able to probe new parameter space for $m_{\rm DM} \gtrsim 10^8$ or $10^9$ GeV, 
other comparatively lower-energy telescopes such as {\sc P-one} show  significant improvements in probing the range $m_{\rm DM} < 10^7$ GeV or $10^8$ GeV. 

As a word of caution, we point out that our constraints are obtained on the basis of the detector specifications, in particular the effective area, that are publicly available. A dedicated thorough assessment of the effective area by the experimental collaborations could lead to significant improvements. For instance, at large masses ($m_{\rm DM} \gtrsim 10^8$ GeV) {\sc Icecube-Gen2} will improve on the {\sc Icecube} constraints by about one order of magnitude (compare the dashed and solid thick red lines in the figures, since they are based on the same statistical approach). At small masses ($m_{\rm DM} \lesssim 10^8$ GeV), however,  {\sc Icecube-Gen2} looses constraining power since the  published effective area is truncated at $E< 10^7$ GeV hence most of the low energy flux is lost.
Similarly, the sensitivity projections for {\sc P-One} and {\sc Trident} for leptonic channels are good at low masses, showing that they will probe an open region of the parameter space, but become subdominant with respect to {\sc Icecube} for $m_{\rm DM} \gtrsim {\rm few} \ 10^6$ GeV: this is the effect of the fact that the public effective areas for these future experiments is truncated at $E \gtrsim 10^7$ GeV, hence most of the high-energy flux from heavy DM is lost. 
Extending the maximal energy for {\sc P-One} and {\sc Trident} will certainly improve their constraining power.  
For the hadronic channels the effect is much less pronounced, since, as discussed above, the neutrino spectrum for these channels is softer and thus falls within the {\sc P-One} and {\sc Trident} energy window. 
Geographical and geometrical considerations also enter into account. For instance, {\sc Grand} is relatively penalized by the position in the northern hemisphere, which sees the galactic center (GC) only partially, and by the rather narrow zenith window of acceptance.

\medskip

\clearpage

\begin{figure*}[!t]
\hspace{-1.8cm}
\begin{minipage}{0.6\textwidth}
\includegraphics[width=\textwidth]{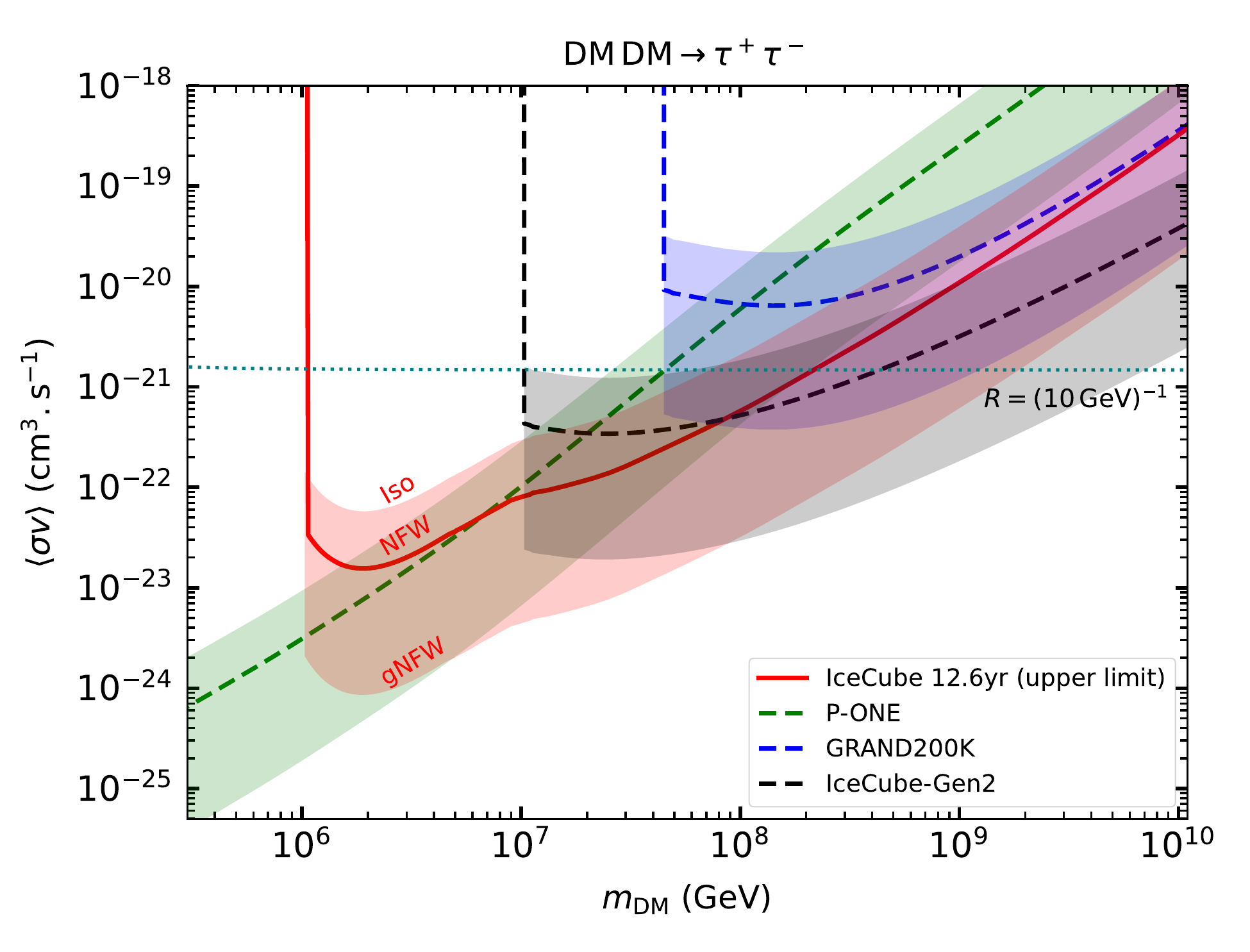}
\end{minipage}
\hspace{-3mm}
\begin{minipage}{0.6\textwidth}
\includegraphics[width=\textwidth]{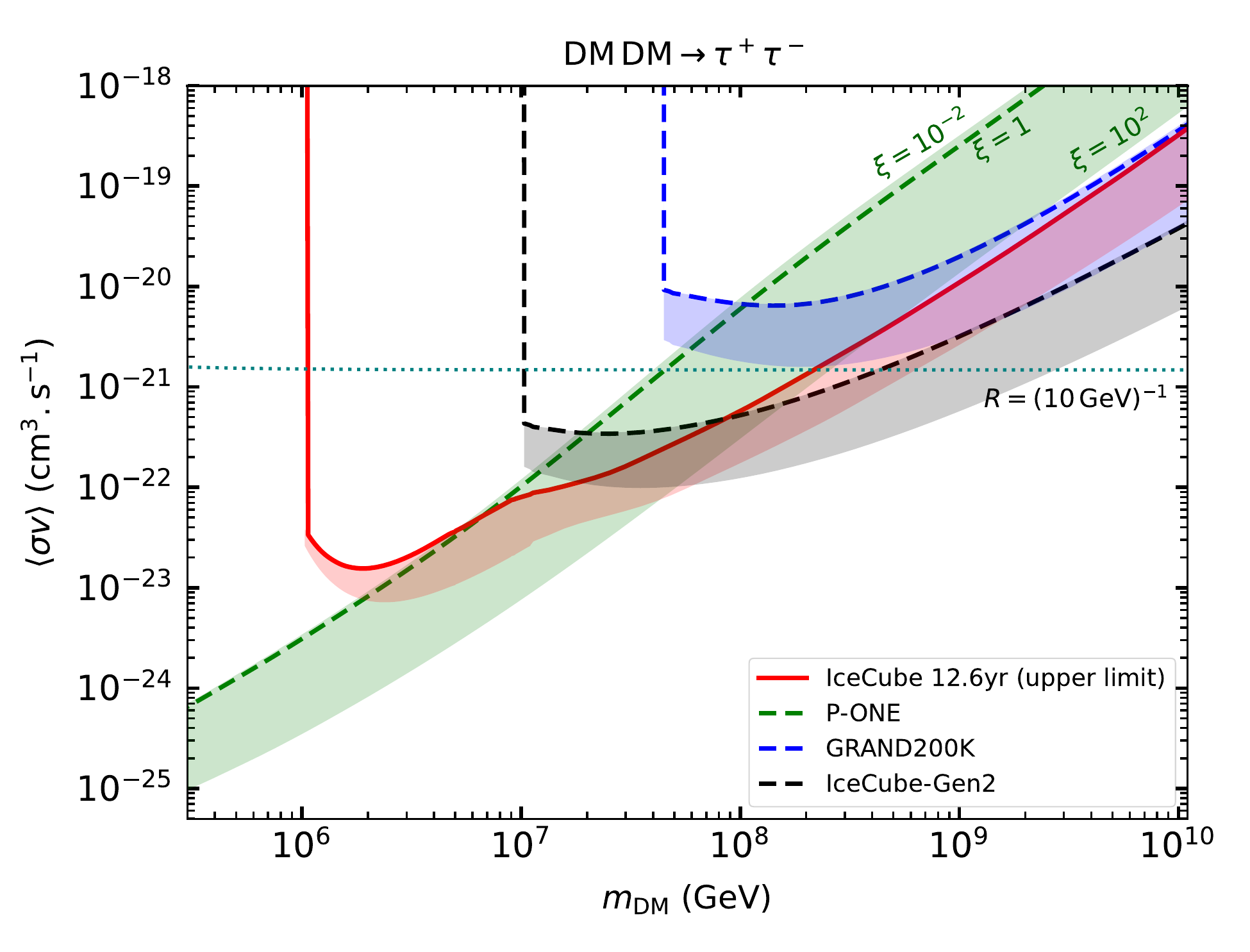}
\end{minipage}

\hspace{-1.8cm}
\begin{minipage}{0.6\textwidth}
\includegraphics[width=\textwidth]{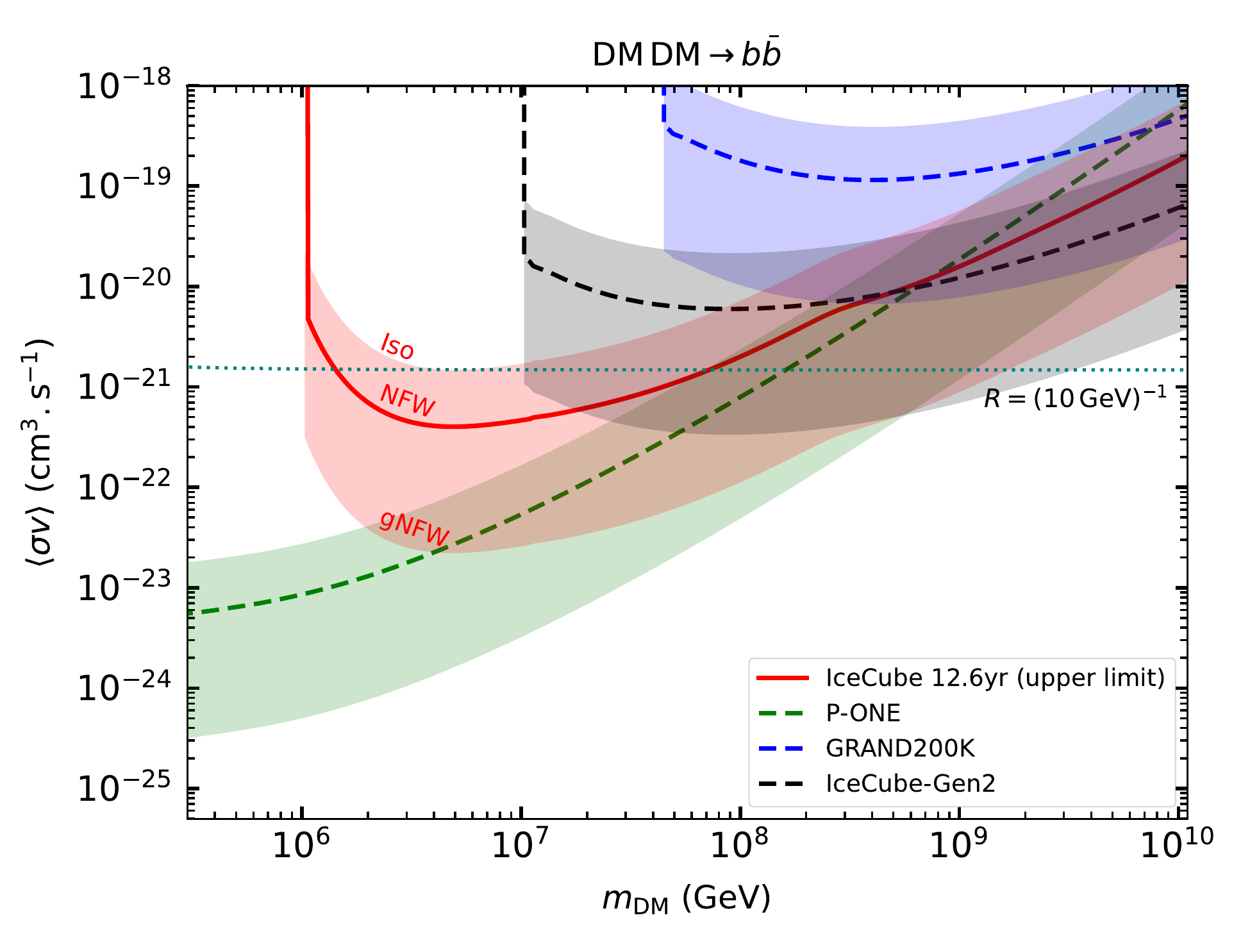}
\end{minipage}
\hspace{-3mm}
\begin{minipage}{0.6\textwidth}
\includegraphics[width=\textwidth]{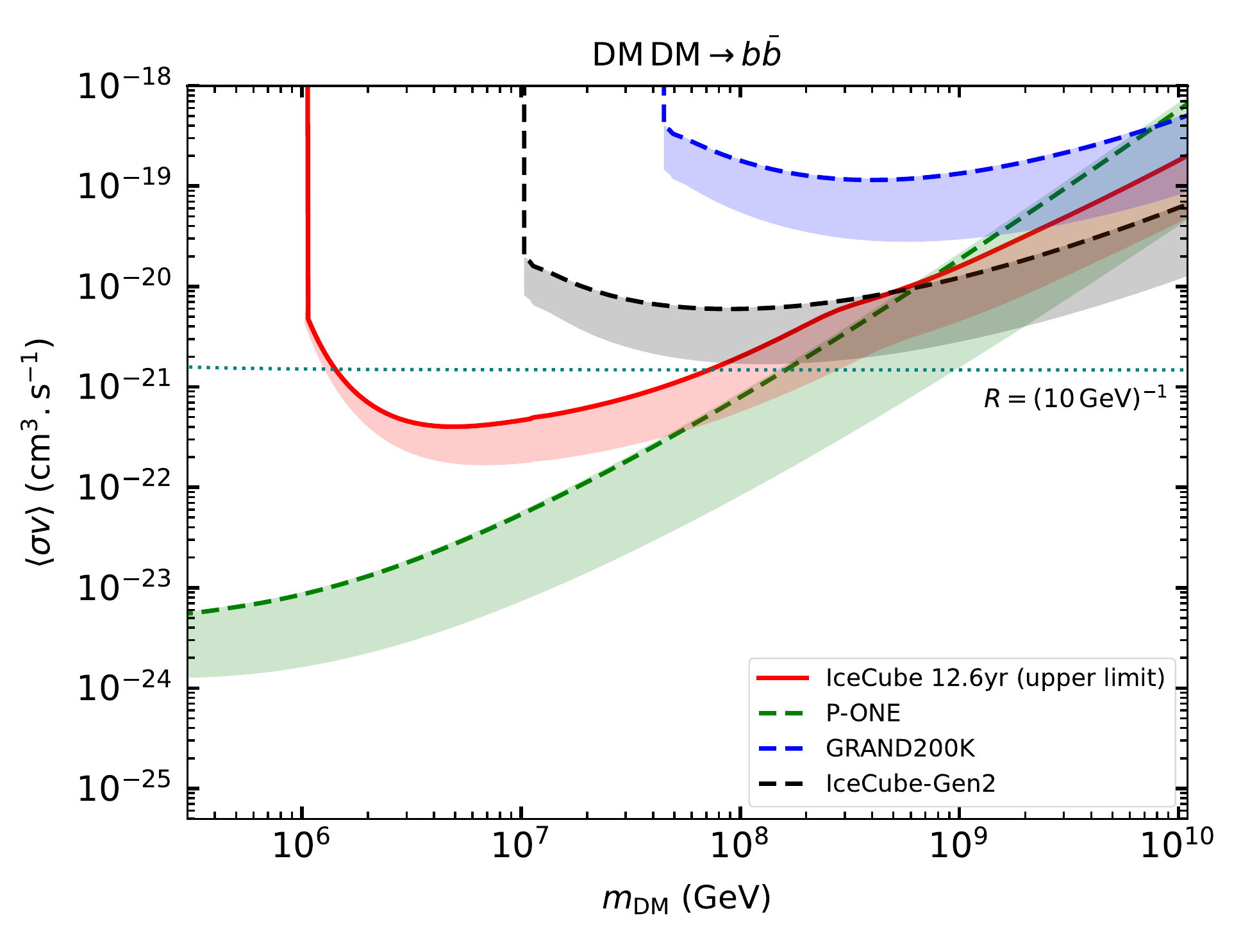}
\end{minipage}
\caption{\em {\bfseries Uncertainties} in the bounds and projections of different neutrino telescopes 
due to the variations of DM profile and cosmological boost 
are shown for $\tau^+\tau^-$ (top panels) and $b\bar{b}$ (bottom panels) 
annihilation channels. The projections for the {\sc Trident} telescope are not shown here 
because they are very similar to those for {\sc P-one}. 
{\it Left column}: Variation of the galactic DM profile 
(using reference cosmological boost $\xi = 1$). The top and bottom of the bands 
correspond to a cored Isothermal and a gNFW DM profile 
respectively. The central lines 
correspond to the reference NFW DM profile used in all previous figures. 
{\it Right column}: Variation of the cosmological boost (using reference galactic DM profile). 
The top (bottom) of the bands correspond to the normalization 
for the cosmological boost parameter $\xi = 10^{-2}$ ($10^{2}$), while the associated 
lines correspond to the reference value $\xi = 1$ used in all previous figures. 
}
\label{fig:sv_mx_uncertainty}
\end{figure*}

The benchmark NFW profile is used for the constraints discussed above. We now consider two other Galactic DM profiles: (1) a cored Isothermal profile and (2) a cuspy NFW (gNFW) profile, which are the same as the ones used in \cite{Cirelli:2025qxx} (see their appendix A.1). 
The left column of Fig.~\ref{fig:sv_mx_uncertainty} presents the uncertainties 
in the neutrino telescope limits 
and projections 
due to different choices for the galactic DM profile. 
The upper and lower parts of the shaded bands correspond to 
respectively the Isothermal and gNFW profiles, while the lines are 
the same limits and projections obtained in the previous figures considering 
the benchmark NFW profile. Here, the extra-galactic contribution in the 
neutrino flux is obtained by keeping the cosmological boost parameter 
same as in the previous figures. These results show that our 
neutrino telescope limits and projections can vary altogether 
by a factor of $\sim$50 considering two extreme choices for the DM profile. 

In addition, we also check the uncertainty in our results due to a variation 
of the cosmological boost parameter $\xi$ (see Eqs. \ref{eq:DM_flux_ExGalactic} 
and \ref{eq:ExGalacticBoost}) in the range $[10^{-2} - 10^2]$ (i.e., varying it by 
two orders of magnitude in both directions about the benchmark value 
$\xi=1$), which spans the range of corresponding uncertainty 
discussed in \cite{Sefusatti:2014vha, Moline:2014xua}. 
The corresponding uncertainties in the neutrino telescope 
bounds and projections are presented in the right column of Fig.~\ref{fig:sv_mx_uncertainty}. 
The upper and lower parts of the shaded bands are for $\xi = 10^{-2}$ and $10^2$, respectively, 
while the lines correspond to the benchmark case $\xi = 1$. 
Here the galactic contribution to the neutrino flux is obtained considering the 
benchmark NFW DM profile. This figure shows that, while the lower value of the cosmological 
boost parameter has almost no effect on the bounds and projections, 
the higher cosmological boost strengthens them by an order of magnitude.

\subsection{Bounds from other observations and comparisons} 

We compare our bounds and projections on annihilating SHDM 
with the existing bounds from the literature. For each annihilation channel, 
this existing upper bound (shown in each plot by the gray shaded region) 
is obtained as a convolution of the limits from different observations: 
{\sc Lhaaso} dwarf galaxies~\cite{LHAASO:2024upb}, {\sc Lhaaso} galactic halo~\cite{Boehm:2025qro} 
(considering their `Min' background model), {\sc Veritas} dwarf galaxies~\cite{Acharyya:2023ptu, VERITAS:2024usn}, previous high energy neutrino observations~\cite{IceCube:2022clp, Guepin:2021ljb, ANTARES:2022aoa} and high-energy cosmic-rays~\cite{Hiroshima:2025jyz}. 
Note that, for some annihilation channels, 
the cut in the existing bounds above a certain mass scale corresponds to the 
availability of the existing bounds up to that mass scale. 

The comparisons show that our new bounds, based on the recent {\sc Icecube-EHE} data, constrain a significant amount of new parameter space for annihilating SHDM, 
previously allowed by existing observations. 
Looking at the different annihilation channels, 
the most significant improvement can be noticed for the mass region 
$10^7 \, {\rm GeV} \lesssim m_{\rm DM} \lesssim 10^9 \, {\rm GeV}$, which is further extended towards a heavier DM mass by considering the statistical 
approach described in Sec.~\ref{sec:Approach_2}. 

\bigskip

In addition, we obtain constraints on SHDM annihilation 
using the observational upper-limits on integrated $\gamma$-ray fluxes,  
reported by different extremely high energy (EHE) 
$\gamma$-ray telescopes, 
such as {\sc Casa-mia}~\cite{CASA-MIA:1997tns}, {\sc Kascade}~\cite{KASCADE:2005ynk}, 
{\sc Kascade-grande}~\cite{KASCADEGrande:2017vwf}, 
Telescope Array ({\sc Ta})~\cite{TelescopeArray:2018rbt}, 
Pierre Auger Observatory ({\sc Pao})~\cite{PierreAuger:2025jwt, PierreAuger:2022uwd, PierreAuger:2024ayl, 
PierreAuger:2022aty} and {\sc Eas-msu}~\cite{Fomin:2017ypo_EASMSU}. 
The combined bound 
for each annihilation channel 
is shown by the orange shaded region in Figs.~\ref{fig:sv_mx_leptonic}, \ref{fig:sv_mx_others_2body} 
and \ref{fig:sv_mx_4body}. The methodology to obtain such bounds is 
similar to the one used in \cite{Chianese:2026cfz} (for a decaying heavy DM) 
and is described below in brief. 

We first obtain the diffuse EHE differential prompt $\gamma$-ray 
fluxes produced from the annihilation of 
galactic DM particles as: 
\begin{equation}
\frac{d\phi_\gamma}{dE_\gamma d\Omega} = 
\frac{1}{4\pi} \frac{\langle \sigma v \rangle}{2 m^2_{\rm DM}} 
\frac{dN_{\gamma}}{dE_\gamma} \, 
\int_{\rm l.o.s} ds \, \, \rho^2_{\rm DM} (r(s, l, b)) \,\, 
e^{-\tau_{\gamma\gamma}(E_\gamma, s, l, b)} \, \, \mathcal{F}_{\rm exp}(l,b) \, ,
\label{eq:DM_gamma_flux}
\end{equation}
where $\tau_{\gamma\gamma}(E_\gamma, s, l, b) = \tau^{\rm CMB}_{\gamma\gamma} (E_\gamma, s) + 
\tau^{\rm SL+IR}_{\gamma\gamma} (E_\gamma, s, l, b)$ represents the optical depth 
of the DM induced $\gamma$-rays, due to their attenuation 
via the pair-production on CMB as well as 
on galactic starlight (SL) and infrared (IR) 
background photons~\cite{Chianese:2026cfz, Chianese:2021jke}. 
The DM induced $\gamma$-spectra $\frac{dN_{\gamma}}{dE_\gamma}$ 
for different annihilation channels are computed using 
\texttt{HDMSpectra}~\cite{Bauer:2020jay}. For the DM distribution 
$\rho_{\rm DM} (r)$ we assume the same benchmark NFW profile 
used to obtain the neutrino telescope constraints. 
Here we consider only the galactic DM contribution, 
since the extra-galactic contribution at EHE energies 
is expected to be heavily attenuated through $\gamma\gamma$ interactions. 
Also, apart from the prompt emission, there can be a secondary 
galactic emission component in terms of the inverse Compton 
emission of DM induced EHE $e^\pm$'s on low-energy background photons. 
However, such a component is typically sub-leading compared to 
the prompt galactic contribution~\cite{Chianese:2021jke, Chianese:2026cfz, Dubey:2026jfa}.

The quantity $\mathcal{F}_{\rm exp}(l,b)$ (equivalent to the fractional visibility 
used in Eq.~(\ref{eq:J_factor}), is the geometrical acceptance efficiency and 
is obtained for the considered ground-based $\gamma$ experiments 
from \cite{Chianese:2026cfz}. 
This function $\mathcal{F}_{\rm exp}(l,b)$ is important 
for all the experiments, such as {\sc Casa-mia}, {\sc Kascake}, {\sc Kascade-grande}, {\sc Ta} and {\sc Pao-sd}\footnote{{\sc sd} stands for the operational mode of the {\sc Pao} which uses the water-Cherenkov detectors within the surface detector ({\sc sd}) stations.} 
(see e.g.~Fig. 1 in \cite{Chianese:2026cfz} for an illustration), 
that have a poor visibility towards the GC region (with a declination of $\sim-29^\circ$), 
since this region gives rise to the dominant signal contribution in the context of annihilating DM.

From Eq.~(\ref{eq:DM_gamma_flux}) we then obtain the angle-averaged 
energy integrated photon flux for an experiment as:
\begin{equation}
\Phi_\gamma (E_\gamma) = \frac{1}{\Delta \Omega_{\rm exp}} 
\int_{E_\gamma} dE'_\gamma \int d\Omega \frac{d\phi_\gamma}{dE'_\gamma d\Omega}
\end{equation}
where $\Delta \Omega_{\rm exp}$ is the field-of-view of the experiment. 
We finally compare such DM induced integrated diffuse gamma-ray flux 
with the corresponding experimental upper-limits 
(see for instance Fig. 1 of \cite{Chianese:2021jke} for an illustration)  
and obtain the upper bound on $\langle \sigma v \rangle$ for a 
given DM mass and annihilation channel, by requiring that the DM signal 
does not overcome the experimental limit at any energy bin.

We present the combined bound from different high-energy 
gamma-ray experiments in Figs.~\ref{fig:sv_mx_leptonic}, \ref{fig:sv_mx_others_2body} 
and \ref{fig:sv_mx_4body}. As can be seen from these figures, compared 
to the upper-bounds obtained with {\sc Icecube-EHE} data, the gamma-ray 
bounds are important only for a very heavy DM, with $m_{\rm DM}$ beyond 
$10^9$ or $10^{10}$ GeV.

\subsection{Bounds on composite DM} 

\begin{figure*}[t]
\centering
\includegraphics[width=0.6\textwidth]{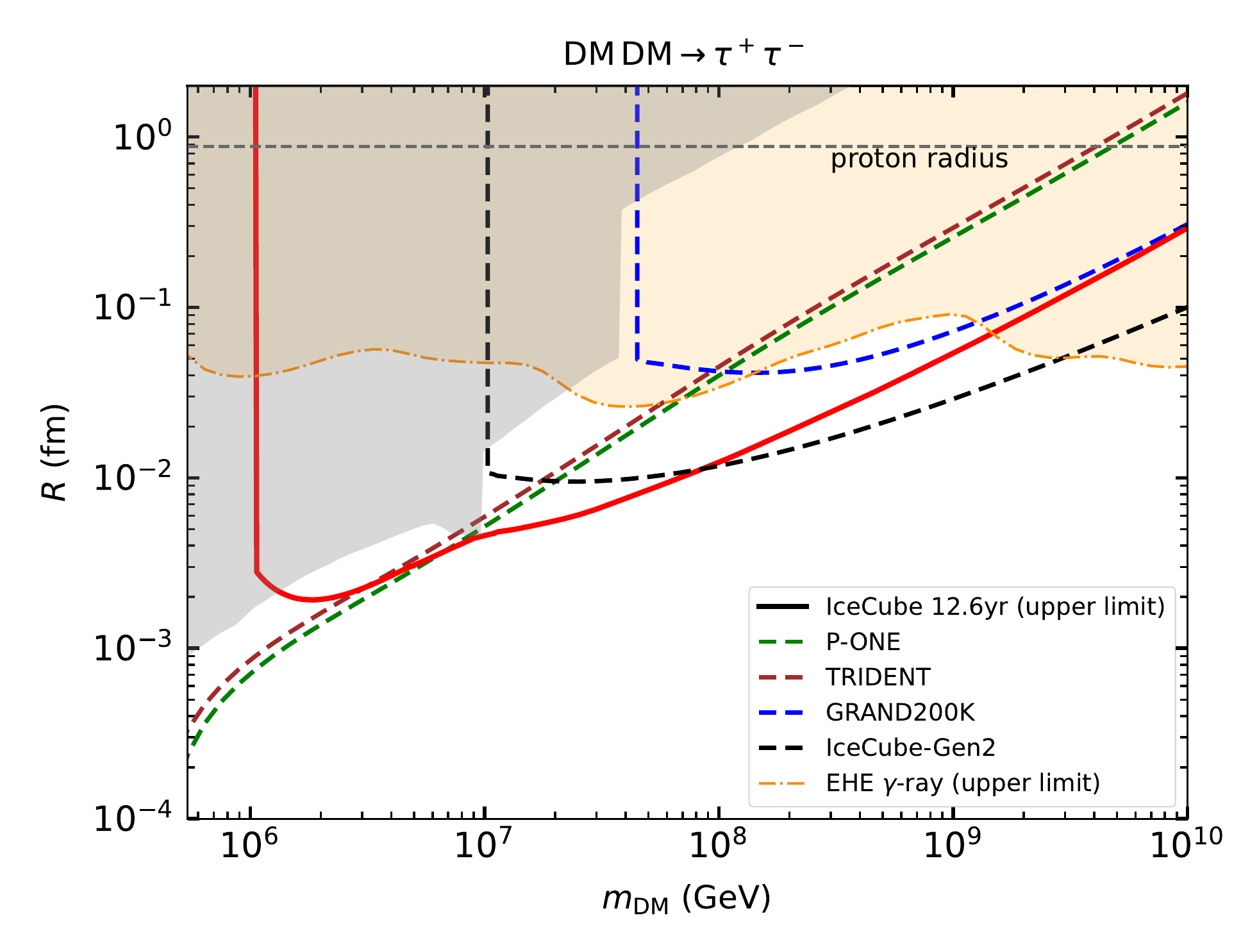}
\vspace{-2mm}
\caption{\em Bounds and projections of the neutrino telescopes on the {\bfseries size of  composite DM}. 
Here the bounds and projections on $\langle \sigma v \rangle$ are translated to the radius $R$ 
using Eq.~\eqref{eq:sv_R_unitary_composite} and considering the reference DM relative velocity 
$v_{\rm rel}\simeq300$ km/s. For comparison, other bounds are also translated 
in the same way (in case of the existing bounds that come from dwarf galaxies, 
this velocity is assumed to be $v_{\rm rel}\simeq10$ km/s). 
The charge radius of proton is indicated by the gray dotted line.} 
\label{fig:Rx_mx}
\end{figure*}

One particularly interesting class of SHDM models that can circumvent the 
unitarity bound on the DM mass (discussed in the introduction) are composite DM models, 
where the DM is not a point-like particle but instead 
has a geometrical cross-section. 
In this case, the composite unitarity bound 
can be rewritten as (see e.g.~\cite{PhysRevLett.64.615, Tak:2022vkb}): 
\begin{equation}
\langle \sigma v \rangle \leq \frac{4\pi}{m^2_{\rm DM} v_{\rm rel}} 
(1 + m_{\rm DM} v_{\rm rel} R)^2 \simeq 4\pi \, v_{\rm rel} R^2
\label{eq:sv_R_unitary_composite}
\end{equation} 
with $R$ being the effective size of the composite DM particle. 
For example, the dotted cyan line in Figs.~\ref{fig:sv_mx_leptonic}, \ref{fig:sv_mx_others_2body}, 
\ref{fig:sv_mx_4body} and \ref{fig:sv_mx_uncertainty} indicates the unitarity limit 
(on $\langle \sigma v \rangle$) corresponding to 
$R = (10 \, {\rm GeV})^{-1} \simeq 0.02\,{\rm fm}$. 
Assuming this is the size of the composite DM particle, the {\sc Icecube-EHE} 
limit constrains the parameter space of annihilating DM in the mass range $10^6\,{\rm GeV} \lesssim m_{\rm DM} \lesssim 10^8\,{\rm GeV}$ 
(for the case of leptonic annihilations).  

By equating this unitarity bound to the limits on $\langle \sigma v \rangle$ derived 
from neutrino telescopes, one can obtain a constraints on 
the radius of $R$ of the composite SHDM. This is illustrated in Fig.~\ref{fig:Rx_mx} 
(for the $\tau^+\tau^-$ annihilation channel for definiteness) where we also show 
for comparison the corresponding limits from other existing observations. 
This shows that the recent {\sc Icecube-EHE} data can constrain 
$R \lesssim 2\times10^{-3} - 0.1\,{\rm fm}$ for a DM mass in the 
range $\sim 10^6 - 10^9\,{\rm GeV}$. Using future telescopes like {\sc Icecube-Gen2} as well as 
{\sc P-one} or {\sc Trident}, such a mass range can be extended 
beyond both the higher and lower ends, respectively.

\section{Conclusions} 
\label{sec:Conclusions}

In this work, we have considered the neutrino signals produced by the annihilation of DM particles with a mass beyond the unitarity bound, i.e.~super-heavy DM. This is a largely unexplored setup, but it is a fully viable one, as argued in the introduction, as soon as deviations from the standard scenario that produces the unitarity bound are allowed. 
In addition, it is a timely one to consider since relevant data exist from {\sc Icecube} and several upcoming neutrino telescopes ({\sc Icecube-Gen2}, {\sc Grand}, {\sc P-One} and {\sc Trident}) will produce more in the coming years. 

We have considered several annihilation channels and we have included both the galactic and extra-galactic components to the DM annihilation flux.

\medskip 

Our main results are shown in Fig.~\ref{fig:sv_mx_leptonic}, \ref{fig:sv_mx_others_2body} and \ref{fig:sv_mx_4body}, for the different annihilation channels. They show that the current {\sc Icecube} data allow to exclude large portions of the parameter space that are currently allowed by the existing neutrino, gamma-ray and cosmic-ray constraints.
Future telescopes will extend the probed parameter space even further, especially at relatively small ($m_{\rm DM} \lesssim 1$ PeV) and large ($m_{\rm DM} \gtrsim 100$ PeV) masses. As commented above, a dedicated effort by the collaborations in order to extend the estimate of the effective areas towards small and large masses with certainly improve the projected constraining power. 

We have also assessed the impact of the astrophysical uncertainties, namely the galactic profile and the cosmological boost factor (see fig.~\ref{fig:sv_mx_uncertainty}). The former has a large impact, up to 2 orders of magnitude in the constraints of the DM annihilation cross-section. The latter as a more moderate, but significant, impact of about one order of magnitude. 

Finally, we have translated the constraints into bounds on the characteristic size of DM, if it is a composite particle (see fig.~\ref{fig:Rx_mx}). 

\medskip 

Our study shows how the one of super-heavy DM is a regime in which existing data (from {\sc Icecube}) and upcoming ones (from {\sc Icecube-Gen2}, {\sc Grand}, {\sc P-One}, {\sc Trident} and possibly other experiments) allow rapid and extensive progress. 
More generally, our work stresses the relevance of exploring scenarios (annihilating SHDM, in our case) that have been relatively neglected in the past because of theoretical biases (the perceived inevitability of the unitarity bound, in this case), 
as long as the nature of dark matter remains a mystery, it is worth exploring all directions.

\small
{\subsubsection*{Acknowledgments}
\footnotesize{
The authors thank Filippo Sala for useful discussions, and  acknowledge the hospitality of the Institut d'Astrophysique de Paris ({\sc Iap}) where part of this work was done. M.C.~also acknowledges the hospitality of the Theory Department at {\sc Cern}, of the Institute for the Fundamental Physics of the Universe ({\sc Ifpu}, Trieste) and of the {\sc Tsung-Dao Lee Institute} (Shanghai), the latter in the context of the {\sc Sorbonne-Tdli} collaboration. 

\noindent Funding and research infrastructure acknowledgments: 
Research grant {\sl DaCoSMiG} from the {\sc 4eu+} Alliance (including Sorbonne Université). This project has also received financial support from the {\sc Cnrs} through the {\sc Miti} interdisciplinary programs ({\sc Gamma-Nu} project).
}}

\bigskip

\normalsize

\bibliographystyle{JHEP}
\bibliography{bibliography.bib}

\end{document}